\documentclass[pdftex,twocolumn,epjc3]{svjour3}          

\RequirePackage[T1]{fontenc}

\RequirePackage{graphicx}
\RequirePackage{mathptmx}      
\RequirePackage{flushend}
\RequirePackage[numbers,sort&compress]{natbib}
\RequirePackage[colorlinks,citecolor=blue,urlcolor=blue,linkcolor=blue]{hyperref}
\usepackage{ulem}
\usepackage{eso-pic}
\usepackage{subcaption}

\usepackage{cuted}
\usepackage{xcolor}
\makeatletter
\expandafter\let\csname opt@amsmath.sty\endcsname\relax
\makeatother
\usepackage{amsmath}
\usepackage{amssymb}
\usepackage{caption}
\usepackage{subcaption}
\usepackage{verbatim}
\usepackage{xcolor}
\usepackage{orcidlink}
\usepackage{booktabs}
\usepackage{slashed}
\usepackage{multirow}
\renewcommand\arraystretch{1.5}
\renewcommand{\eqref}[1]{Eq.~(\ref{#1})}

\journalname{Eur. Phys. J. C}

\begin{document}

\AddToShipoutPictureBG*{%
  \AtPageUpperLeft{%
    \hspace{\paperwidth}%
    \raisebox{-1.5cm}{%
      \makebox[0pt][r]{%
        \small\texttt{DESY-2026-187}\hspace{1.8cm}%
      }%
    }%
  }%
}

\title{Extra Neutral Gauge Bosons at a Muon Collider: \\ $Z'$ Reach and Discrimination}

\author{Vivan Bhatt\thanksref{e4,addr1}
        \,\orcidlink{0000-0002-7293-1563}
        \and
        Ian M. Lewis\thanksref{e1,addr1}
        \,\orcidlink{0000-0002-9484-0312}
        \and
        Krzysztof M\k{e}ka{\l}a\thanksref{e2,addr2,addr3}
        \,\orcidlink{0000-0003-4268-508X}
        \and
        J\"urgen Reuter\thanksref{e3,addr4}
        \,\orcidlink{0000-0003-1866-0157}
}

\thankstext{e4}{\textit{vivanbhatt@ku.edu}}
\thankstext{e1}{\textit{ian.lewis@ku.edu}}
\thankstext{e2}{\textit{mekala@lnf.infn.it}}
\thankstext{e3}{\textit{juergen.reuter@desy.de}}

\institute{Department of Physics and Astronomy, University of Kansas, Lawrence, KS 66045, USA\label{addr1}
\and
INFN, Laboratori Nazionali di Frascati, Via E. Fermi 54, I-00044 Frascati (RM), Italy\label{addr2}
\and
Center for Particle Physics Siegen, University of Siegen, Walter-Flex-Str. 3, 57072 Siegen, Germany\label{addr3}
\and
Deutsches Elektronen-Synchrotron DESY, Notkestr. 85, 22607 Hamburg, Germany\label{addr4}}

\date{Received: XXX / Accepted: XXX}

\maketitle

\begin{abstract}
New physics extensions of the Standard Model gauge group generally predict additional gauge bosons. In this work, we probe a large set of such models with extra neutral gauge bosons ($Z'$) at a future multi-TeV muon collider. Cross sections for fermion-antifermion pair production along with chiral and angular asymmetries are sensitive to off-shell contributions of $Z'$ bosons with masses well beyond the collision energy. We account for systematic uncertainties from detector projections and show that hadronic final states complement the information from previous leptonic studies. Combining hadronic and leptonic final states considerably extends the mass reach beyond existing bounds and projections for the high-luminosity LHC. We find that a 10 TeV muon collider could probe $Z'$ masses up to 120\,TeV. Furthermore, for all considered BSM models with a $Z'$ mass that is discoverable, all of the alternative BSM hypotheses remain distinguishable from it at the 95\% confidence level.

\end{abstract}

\sloppy

\section{Introduction}

The Standard Model (SM) of particle physics is one of the most well-tested theories thus far, having been probed to very high precision at various collider facilities, and explaining phenomena across multiple orders of magnitude in energy and cross-section. However, despite its unprecedented success, several well-known observations remain unexplained within the realm of Standard Model physics. In addition to attempts to devise a well-motivated ultraviolet-complete unified theory, multiple extensions of the Standard Model have been proposed to explain one or more Beyond the Standard Model (BSM) phenomena by adding scalar or fermionic sectors, as well as new gauge symmetries beyond the SM gauge group $\mathcal{G}_{SM} = SU(3)_c \times SU(2)_L \times U(1)_Y$. These new gauge symmetries and their accompanying neutral gauge bosons (denoted henceforth as $Z'$) make for a popular tool in the model builder's toolbox, as they provide a relatively generic framework to study deviations from the Standard Model arising from simplified or effective theories without necessarily subscribing to a particular ultraviolet-complete BSM theory. For example, while \textit{Grand Unified Theories} (GUTs)~\cite{Georgi:1974sy,Pati:1974yy,Fritzsch:1974nn,Gell-Mann:1979vob,Slansky:1981yr} usually predict the existence of additional gauge bosons due to their larger-rank symmetry groups, simpler extensions of the SM also often extend the gauge sector without any claims of an ultraviolet-complete theory~\cite{Leike:1998wr}. The motivation for these BSM extensions with additional gauge bosons, reviewed for example in \cite{Langacker:2008yv}, arises from a quest to explain a myriad of open questions, such as neutrino masses~\cite{Ma:1995xk, Keith:1996fv, Barger:2003zh, Kang:2004ix, King:2005jy, Mohapatra:1974gc}, the dark-matter mystery~\cite{deCarlos:1997yv, Nakamura:2006ht, Barger:2007nv, Lee:2007mt, Belanger:2007dx}, or even probe more exotic phenomena like flavor non-universality~\cite{Langacker:2000ju, Baek:2006bv}. Simplified models with $Z'$ bosons, such as those discussed in ~\cite{ParticleDataGroup:2022pth,Leike:1998wr,Langacker:2008yv}, thus allow for the parameterization of a wide range of BSM models.

$Z'$ bosons with masses up to approximately 5\,TeV~\cite{CMS:2026gdz, CMS:2025wqy, ATLAS:2023vxg, ATLAS:2019fgd, ATLAS:2019erb, CMS:2019gwf, ATLAS:2020fry, CMS:2021ctt, CMS:2021klu,Alvarez:2020yim, Lozano:2021zbu} have already been excluded at the Large Hadron Collider (LHC) at CERN with limits expected to be raised to close to 8 TeV~\cite{ATLAS:2018tvr, CMS:2022gpi, Queiroz:2024ipo} at the upcoming High Luminosity version (HL-LHC)~\cite{ZurbanoFernandez:2020cco}. Proposed $e^+e^-$ colliders such as the Future Circular Collider FCC-ee~\cite{FCC:2018evy}, the Circular Electron Positron Collider (CEPC)~\cite{CEPCStudyGroup:2023quu}, or linear accelerators such as the Compact LInear Collider (CLIC), the International Linear Collider (ILC) \cite{ILC:2013jhg,Behnke:2013lya,Aicheler:2012bya,Linssen:2012hp} or Linear Collider Facility (LCF)~\cite{LinearColliderVision:2025hlt} could probe masses up to almost 20\,TeV ~\cite{Cvetic:1995zs, Leike:1996pj, Leike:1998wr, Godfrey:2005pm, Osland:2009dp, Andreev:2012cj, Han:2013mra, Godfrey:2013eta, Kapukchyan:2013hfa, Pankov:2017dkv, Gulov:2017uqa}. Due to the absence of a complex composite structure as in the case of protons, the elementary point-like nature of leptons allows for a clean collision environment as well as more precise longitudinal momentum information\footnote{It is important to note, however, that precision studies require careful consideration of the muon parton distribution functions when high-energy collisions are studied by applying a collinear factorization approximation~\cite{Chen:2016wkt,Han:2020uid,Garosi:2023bvq,Han:2026edr}.}.

Muons, being over 200 times heavier than electrons, can be efficiently accelerated in more compact rings, as the bremsstrahlung is inversely proportional to the quartic power of the mass. Muon colliders thus offer a two-pronged tool: precision studies of the SM and high-energy BSM searches for new physics. However, the finite lifetime of the muon presents a unique challenge for accelerator as well as detector design. Recent progress in the research and development of technologies essential to the Muon Collider accelerator design~\cite{InternationalMuonCollider:2025sys}, especially in the form of the successful demonstration of muon cooling~\cite{MuonCollider:2022glg}, has brought about renewed interest in a multi-TeV muon collider as the next discovery machine at the energy frontier of particle physics. A high priority in the 2022 US Snowmass Community Summer Study~\cite{MuonCollider:2022ded, MuonCollider:2022nsa,Aime:2022flm,MuonCollider:2022xlm} and the Particle Physics Project Prioritization Panel (P5) report~\cite{P5report}, as well as interest in Europe via the International Muon Collider Collaboration (IMCC) suggested in the penultimate European Particle Physics Strategy Update (EPPSU 2020)~\cite{Accettura:2023ked,EuropeanStrategyGroup:2020pow} encourage theoretical studies supporting the physics case for future muon colliders~\cite{Mekala:2023diu,Mekala:2023kzo,Kling:2025zsb}) in addition to experimental efforts for full detector performance simulations \cite{MuonCollider:2022ded} and new detector concepts for mitigating the challenges such as beam-induced background (BIB) posed by a muon collider \cite{bell2025maia, andreetto2026music}. 

At a 10 TeV muon collider, which can probe $Z'$ mass regions not yet excluded by the LHC, several resonant production channels have already been studied in the literature \cite{Lu:2024qrf, Lu:2023jlr, Martinez-Martinez:2024lez,Bigaran:2026qms} (the same applies to plasma-wakefield electron-positron colliders~\cite{Gessner:2025acq,HALHF:2026hzm}). There have been many studies of $Z'$s at a muon collider~\cite{Chen:2022msz,Lu:2023jlr,Korshynska:2024suh,Arai:2026jtc,A:2026pug}. Due to its clean kinematics and environment, a 10\,TeV $\mu^+\mu^-$ collider could exclude even a 65\,TeV $Z'$~\cite{Korshynska:2024suh} with $e^-e^+$ and $\tau^-\tau^+$ final states.  These previous studies have focused on either a subset of fermion-antifermion final states and/or a specific model. In this study we go beyond the previous work by considering a large number of $Z'$ models and account for all leptonic and hadronic fermion-antifermion final states. That is, this is a comprehensive study on the sensitivity of a multi-TeV muon collider to $Z'$ models. 

Section \ref{sec:theory_intro} provides a short review of the studied models and the properties of their accompanying neutral gauge bosons, while Section \ref{sec:analysis} details the hadronic and leptonic observables used in this study, along with the analysis procedure for the results presented in Section \ref{sec:results}. The most important findings of this study are summarized in Section \ref{sec:conclusions}. In several appendices, we collect technical details of our study: 
the special cuts for final-state muons in~\ref{App:tchannel}, details on the set of Monte Carlo truth-level observables in~\ref{App:obs}, technicalities on top and tau decay channels in~\ref{App:decay}, the treatment of nuisance parameters in~\ref{App:nuisance}, and details on the statistical framework in~\ref{App:stats}.

\section{Extended Gauge Sectors}
\label{sec:theory_intro}

The LHC has not yet observed any signs of new gauge symmetries up to the TeV scale, leaving no hints or preferences for any specific model. The models considered in this study have thus been selected to maximally span the theory space, covering both weakly and strongly coupled regimes, leading to diverse phenomenological consequences. We introduce only a single new $Z'$ with flavor-diagonal couplings to the SM fermions and no other new physics. This effective $Z'$ model enables the study of the ensuing heavy neutral gauge bosons that interact with the SM matter content via the generic neutral-current Lagrangian \cite{Hewett:1988xc,Leike:1998wr,Langacker:2008yv,Gulov:2017uqa}:
\begin{eqnarray}
-\mathcal{L}_{NC}&=&e A_{\mu} J_{A}^\mu + g_Z Z_{\mu} J_{Z}^\mu +g_{Z'} Z_{\mu}^\prime J_{Z'}^\mu,
\nonumber\\
J_{A}^\mu &=& \sum_f \bar f \gamma^\mu  q_f f,
\nonumber\\
J_{Z}^\mu &=& \sum_f \bar f \gamma^\mu  (v_f^{SM}-\gamma_5a_f^{SM}) f,
\nonumber\\
J_{Z'}^\mu &=& \sum_f \bar f \gamma^\mu  (v_f-\gamma_5a_f) f,
\label{eq:lagrangian}
\end{eqnarray}
where $f$ denotes the SM fermions, $A$ is the photon, $Z$ is the SM neutral gauge boson, $Z'$ is the new heavy neutral gauge boson, $e$ is the positron charge, $g_Z$ and $g_{Z'}$ are the gauge couplings of the corresponding bosons, $q_f$ is the fermion electric charge in units of $e$, $v_f^{SM}$ and $a_f^{SM}$ are the vector and axial-vector coupling of the fermion to the SM $Z$ boson, and $v_f$ and $a_f$ are the vector and axial-vector couplings to the new neutral gauge boson, respectively. The arbitrary splitting of the couplings into a prefactor $g_{Z'}$ and vector-/axial-vector components $v_f,a_f$ does not affect the physics. Still, it follows the customs carried over from the SM and has model-dependent origins as discussed below.

\begin{table}[t]
\centering
\small
\renewcommand{\arraystretch}{1.15}
\setlength{\tabcolsep}{4pt}
\begin{tabular}{c c}
\hline
Model & $g_{Z'}$ \\
\hline
SSM
& $\frac{e}{s_W c_W}$ \\[2mm]

$E_6$
& $\frac{e}{c_W}$ \\[2mm]

LR
& $\frac{e}{c_W}$ \\[2mm]

ALR
& $ \frac{e}{s_W c_W\sqrt{1-2s_W^2}}$ \\[2mm]

LH
& $ \frac{e}{s_W}$ \\[2mm]

USLH
& $ \frac{e}{c_W\sqrt{3-4s_W^2}}$ \\[2mm]

$U(1)_X$
& $ \frac{e}{4c_W}$ \\
\hline
\end{tabular}
\caption{The $Z'$ coupling constants in the models considered here, with the cosine and sine of the Weinberg angle denoted by $c_W$ and $s_W$, respectively. The description of
the models, as well as the choice of model-specific
parameters, is given in the main text. The table and notation are adapted from \cite{Gulov:2017uqa}.}
\label{table:coupling_constants}
\end{table}

The Sequential Standard Model (SSM)~\cite{Barger:1980dx,Robinett:1981yz,Altarelli:1989ff} is chosen because -- even though it cannot be embedded into a renormalizable GUT-like model -- it has often been used as a standard candle for $Z'$ searches because of its shared phenomenological features with the SM and the accompanying relatively large couplings. On the other hand, multiple studies have used the models with $E_6$~\cite{achiman1978quark,London:1986dk} as the GUT gauge group with a low-energy superstring action, before being broken down to the SM gauge group via intermediate groups like $SU(5)$~\cite{Georgi:1974sy}, $SO(10)$~\cite{Fritzsch:1974nn}, Pati-Salam $SU(4)\times SU(2)_L \times SU(2)_R$~\cite{Pati:1974yy}, or trinification $SU(3)^3$~\cite{Glashow:1984gc}, as the subsequent rank reduction from six to four for the SM leads to two additional neutral gauge bosons. The Left-Right Symmetric model (LR)~\cite{Pati:1974yy, Mohapatra:1974gc, Mohapatra:1979ia, Mohapatra:1980yp} is a simple class of low-scale effective theories of Pati-Salam or trinification with multi-step breaking over several GUT scales~\cite{Kilian:2006hh,Braam:2010sy}. These variants, including the Alternative Left-Right model (ALR)~\cite{PhysRevD.36.274,Ashry_2015}, exhibit mixing between different $Z'$ bosons, leading to a non-trivial effect on the model discrimination as well as the reconstruction of the ultraviolet-scale model~\cite{Braam:2011xh,Rizzo:2012rf}. In addition to these weakly coupled and GUT-inspired models, there is a large class of models with additional symmetries within a new strongly coupled sector, which have been gauged away to evade the pitfalls of massless Nambu-Goldstone modes and are thus characterized by partial or total compositeness. One such example is the class of Littlest Higgs models (LH)~\cite{Arkani_Hamed_2002,Han_2003,Kilian:2003xt} or the Universal Simplest Little Higgs model (USLH)~\cite{Schmaltz_2004,Kilian:2004pp,Kilian:2006eh} with a simpler gauge-breaking scheme. Additionally, some strongly-coupled models can also be used to study theories with additional space-time dimensions, like universal extra dimensions~\cite{Appelquist:2000nn,Han:1998sg}, or (by their dual description to warped extra dimensions~\cite{Randall:1999ee}) via a minimal anomaly-free extension like the $U(1)_X$ model~\cite{Oda:2015gna,iso2009classically}.

\begin{table}[t]
\centering
\small
\renewcommand{\arraystretch}{1.15}
\setlength{\tabcolsep}{4pt}
\begin{tabular}{c c c c c}
\hline
 $f$ & $\nu$ & $e$ & $u$ & $d$ \\
\hline
\multicolumn{5}{c}{SSM} \\
$2v_f$
& $\frac{1}{2}$
& $-\frac{1}{2}+2s_W^2$
& $\frac{1}{2}-\frac{4}{3}s_W^2$
& $-\frac{1}{2}+\frac{2}{3}s_W^2$
\\
$2a_f$
& $\frac{1}{2}$
& $-\frac{1}{2}$
& $\frac{1}{2}$
& $-\frac{1}{2}$
\\
\hline

\multicolumn{5}{c}{$E_6$} \\
$2v_f$ 
& $3A+B$
& $4A$
& $0$
& $-4A$
\\
$2a_f$ 
& $3A+B$
& $2(A+B)$
& $2(B-A)$
& $2(A+B)$
\\
\hline

\multicolumn{5}{c}{LR} \\
$2v_f$ 
& $\frac{1}{2\alpha}$
& $\frac{1}{\alpha} - \frac{\alpha}{2}$
& $\frac{\alpha}{2}-\frac{1}{3\alpha}$
& $-\frac{\alpha}{2}-\frac{1}{3\alpha}$
\\
$2a_f$ 
& $\frac{1}{2\alpha}$
& $\frac{\alpha}{2}$
& $-\frac{\alpha}{2}$
& $\frac{\alpha}{2}$
\\
\hline

\multicolumn{5}{c}{ALR} \\
$2v_f$
& $s_W^2-\frac{1}{2}$
& $\frac{5}{2}s_W^2-1$
& $\frac{1}{2}-\frac{4}{3}s_W^2$
& $\frac{1}{6}s_W^2$
\\
$2a_f$
& $s_W^2-\frac{1}{2}$
& $-\frac{1}{2}s_W^2$
& $s_W^2-\frac{1}{2}$
& $-\frac{1}{2}s_W^2$
\\
\hline

\multicolumn{5}{c}{LH} \\
$2v_f$ 
& $\frac{c}{4s}$
& $-\frac{c}{4s}$
& $\frac{c}{4s}$
& $-\frac{c}{4s}$
\\
$2a_f$ 
& $\frac{c}{4s}$
& $-\frac{c}{4s}$
& $\frac{c}{4s}$
& $-\frac{c}{4s}$
\\
\hline

\multicolumn{5}{c}{USLH} \\
$2v_f$
& $\frac{1}{2}-s_W^2$
& $\frac{1}{2}-2s_W^2$
& $-\frac{1}{2}+\frac{4}{3}s_W^2$
& $-\frac{1}{2}+\frac{1}{3}s_W^2$
\\
$2a_f$ 
& $\frac{1}{2}-s_W^2$
& $\frac{1}{2}$
& $-\frac{1}{2}$
& $-\frac{1}{2}+s_W^2$
\\
\hline

\multicolumn{5}{c}{$U(1)_X$} \\
$2v_f$ 
& $-x_H-x_\Phi$
& $-3x_H-x_\Phi$
& $\frac{5}{3}x_H+\frac{1}{3}x_\Phi$
& $-\frac{1}{3}x_H+\frac{1}{3}x_\Phi$
\\
$2a_f$
& $-x_H$
& $x_H$
& $-x_H$
& $x_H$
\\

\hline
\end{tabular}
\caption{The vector and axial-vector $Z'$ couplings to quarks and leptons in the models considered here, with the cosine and sine of the Weinberg angle denoted by $c_W$ and $s_W$, respectively. The description of the models, as well as the choice of model-specific parameters, is given in the main text. 
The table and notation are adapted from \cite{Gulov:2017uqa}.}
\label{table:couplings} 
\end{table} 

All the model benchmarks studied here are flavor-universal, \textit{i.e.}, the three fermion generations have the same couplings to the $Z'$. For simplicity, the possibility of a top-philic or tau-philic $Z'$ is not considered in this conservative study of generic models.
In particular, Little Higgs models can have non-universal top couplings, but the deviation from universality, proportional to the ratio of the EW and Little Higgs scales, is neglected here. Table \ref{table:coupling_constants} lists the coupling constants $g_{Z'}$, and Table \ref{table:couplings} lists the respective axial $a_f$ and vector $v_f$ couplings of the $Z'$  to the SM quarks and leptons.
For the $E_6$ models, the specific values of the 
mixing angle $\beta =0$, $\pi/2$, $\arctan(-
\sqrt{5/3})$ correspond to the so-called $\chi$, $\psi$ and $\eta$ models, respectively. The $\chi$ model with $\beta =0$ is used in this analysis as a representative case. For the LR
model, the mixing angle between the two $SU(2)$
groups has to be in the range
$\sqrt{2/3}\le\alpha\le\sqrt{c_W^2/s_W^2-1}$, with the upper bound for $\alpha$ being used here. For the LH
model, the mixing angles between the two $SU(2)$
groups obey $1/10 \le c/s \le 2$, and this study uses $c/s\equiv 1$.

\section{Analysis Procedure}
\label{sec:analysis}

\subsection{Muon Collider Benchmarks}

Current muon collider proposals describe a staged machine, with two collision energies of 3 TeV and 10 TeV~\cite{Accettura:2023ked,InternationalMuonCollider:2025sys}. The experimental effort has led to full detector simulations \cite{MuonCollider:2022ded} and to two proposed detector designs for the two interaction points: Muon Accelerator Instrumented Apparatus (MAIA) \cite{bell2025maia} and MUon System for Interesting Collisions (MUSIC) \cite{andreetto2026music}. To probe the $Z'$ boson mass reach of a muon collider, both $3$ and $10$ TeV possible stages are considered.  The current accelerator design assumes a target integrated luminosity of 10 ab$^{-1}$ for a 10 TeV machine. This study also considers the first phase of the staged proposal --- a 3 TeV machine with an integrated luminosity of 1 ab$^{-1}$. One can extrapolate the results by assuming that the integrated luminosity scales approximately quadratically with the square of the collision energy, as seen in Table \ref{table:luminosity}. The tagging and reconstruction efficiencies from muon collider or other future detector studies are used where available, along with conservative estimates from LEP and LHC~\cite{andreetto2026music, bell2025maia, MuonCollider:2022ded, suehara2026jet, liang2024jet, smiljanic2022systematic, cms2023measurement, aaboud2019electron, abramowicz2017higgs, vallahiggs, glioti2025flavor}.

\begin{table}[t]
\centering
\small
\renewcommand{\arraystretch}{1.15}
\setlength{\tabcolsep}{4pt}
\begin{tabular}{c c}
\hline
Center of Mass Energy ($E_\text{CM}$) & Integrated Luminosity ($\mathcal{L}_\text{int}$) \\
\hline
$3$ TeV & $1\,\text{ab}^{-1}$\\[1mm]

 $10$ TeV & $10\,\text{ab}^{-1}$\\[1mm]

 $\sqrt{s}$ & $\approx10\,\text{ab}^{-1} \left(\frac{\sqrt{s}}{10\,\text{TeV}}\right)^2$ \\
\hline
\end{tabular}
\caption{The collider energy stages considered in this work, along with the expected scaling for the integrated luminosity over the lifetime of the collider.}
\label{table:luminosity}
\end{table}

\subsection{Neutral Current Process}

The masses under study here are all above the proposed muon-collider energy, and the collider thus runs in an off-peak regime where the Born approximation provides reasonable results \cite{Leike:1998wr}. Analytical as well as Monte Carlo results empirically show that the kinematics do not depend on the exact width of the $Z'$ boson, and the width can thus be neglected. The study implements Monte Carlo simulations carried out using the event generator framework Whizard 3.1 \cite{Kilian_2011, moretti2001omega,Bredt:2022dmm} with a custom UFO model file \cite{Christensen:2010wz, Degrande:2011ua, Darme:2023jdn} implementing the generic $Z'$ Lagrangian of Eq. (\ref{eq:lagrangian}). Monte Carlo simulations are required to account for the full top quark spin density matrix, as simple analytic expressions for massless two-to-two processes do not produce sufficiently accurate results.

\begin{figure}[!htbp]
\centering
\begin{subfigure}[t]{0.48\linewidth}
\vspace{0pt}
\centering
\includegraphics[width=.99\textwidth]{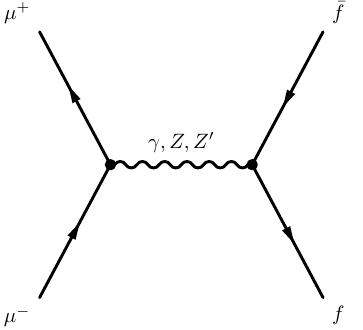}
\caption{s-channel $\mu^-\mu^+ \to f\bar{f}$ for all SM fermions $f$.}
\label{fig:fd-s}
\end{subfigure}\hfill
\begin{subfigure}[t]{0.48\linewidth}
\vspace{0pt}
\centering
\includegraphics[width=.99\textwidth]{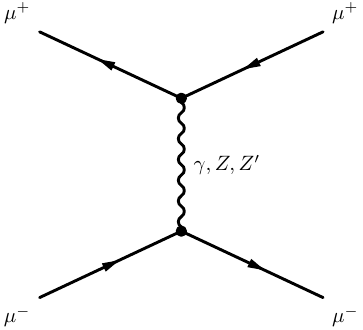}
\caption{t-channel $\mu^-\mu^+ \to \mu^-\mu^+$.}
\label{fig:fd-t}
\end{subfigure}
\caption{Feynman diagrams for the neutral current process being considered.}
\end{figure}

The process being studied is the $\mu^+\mu^-\to f\bar f$ neutral current scattering process for all Standard Model fermions $f$, as shown in Fig. \ref{fig:fd-s}. The heavy $Z'$ can be detected indirectly via its interference with the SM bosons. For all final-state quarks as well as electrons and $\tau$ leptons, this is a purely s-channel process, but the muon final state has a contribution from t-channel processes as well (Fig. \ref{fig:fd-t}). The t-channel contribution contains a forward pole that is removed by appropriate cuts, similar to the method used in Ref.~\cite{Davoudiasl:2026qrn}. More details on the forward pole and the selection of cuts can be found in \ref{App:tchannel}. The rest of this section describes the observables used for the study and their accompanying systematics, as well as the test statistic used for exclusion. 

\subsection{Final State Observables}
\label{sec:observables}

A previous study considered the possibility of polarized muon beams~\cite{Korshynska:2024suh}, showing that the $\tau$ polarization measurement provided the same sensitivity as the polarized beams.  For the flavor-universal models under consideration, the $\tau$ and $\mu$ chiral couplings are the same, and $\tau$ and $\mu$ polarization contain the same information. Hence, this current study does not consider partially polarized muon beams and only utilizes the final-state polarization where it can be reasonably reconstructed experimentally.
 
We consider Monte Carlo truth-level final states in 22 event categories: 
\begin{align}
  O_{\rm true}=(&
e_F,e_B,\mu_F,\mu_B,
\tau_{F,-},\tau_{B,-},\tau_{F,+},\tau_{B,+},
\nonumber\ \\
&u_F,u_B,d_F,d_B,s_F,s_B,c_F,c_B,b_F,b_B,
\nonumber\ \\
&t_{F,-},t_{B,-},t_{F,+},t_{B,+})^T,\label{eq:obs_vec}
\end{align}
where the event counts are labeled by their fermion species, the subscript $F$ ($B$) indicates forward (backward) events, and the subscript $-$ ($+$) indicates left-helicity (right-helicity)  particles.  At the analysis level, we only preserve forward/backward information when a charge can be reasonably determined, and only consider helicity information for $\tau$s and tops.  In practice, we only take into account the helicities of the particles but not their corresponding antiparticles. Tagging the helicities of both particles and antiparticles would introduce additional uncertainty, and, since we only consider $Z'$ models, tagging the helicity of the particle per event is sufficient.

Every event count in Eq.(\ref{eq:obs_vec}) is, in principle, directly observable at a collider, except for the $\tau$ and top polarizations.  Colliders do not measure spin, and the helicities must instead be inferred from their decay products. Since we produce on-shell final-state tops and $\tau$s, we can utilize the well-known angular distributions of their decay products in the parent rest frame, which depend on the helicities of the parent particle. Hence, we use the truth-level helicity information from Whizard and probabilistically determine whether the decay products would be oriented forward or backward in the parent $\tau$ or top's rest frame. These decay products can then serve as a polarimeter with a decay-mode-dependent spin-analyzing power. For example, for semi-leptonic top pairs where the charged lepton serves as the polarimeter, 

\begin{equation}
    N_{t,\pm} = \hat N_{t,\pm}\times \textrm{BR}_{\textrm{semi-leptonic}}\times P\left(l^+_{F/B}|t,\pm\right),
\end{equation}
where the number of top quarks tagged with a particular helicity $N_{t,\pm}$ is the product of the number of top quarks with the same truth helicity $\hat N_{t,\pm}$, the semi-leptonic branching ratio $\textrm{BR}_{\textrm{semi-leptonic}}$, and the probability of a top quark with the given helicity emitting a charged lepton in the forward or backward direction. The polarimeter for the $\tau$ is also treated similarly, as detailed in ~\ref{App:decay}. 

Once we have the event counts in Eq.~(\ref{eq:obs_vec}), we must consider experimental resolution and jet mistagging.  Prompt electron and muon reconstruction is guided by muon-collider detector studies \cite{andreetto2026music}.  After combining the detector hemisphere counts for light jets $u, d, s, c$, we consider mistagging among the 11 jet species, $\{b,\bar b,c,\bar c,s,\bar s,u,\bar u,d,\bar d,g\}$, but not the top.
Mistagging can cause the event counts to migrate among the different jet flavors. We use migration probabilities informed by CEPC and ILD projections~\cite{liang2024jet, suehara2026jet}. After we have realistic event counts at the detector level, the detector-level $u,\bar{u},d,\bar{d},s,\bar{s},c,\bar{c}$ jets are combined into a charge-blind light-quark category $q$. We preserve the charge information for bottom quarks. Details of this procedure can be found in ~\ref{App:obs}. 

For the top final states, we use fully hadronic $t\bar t$ events only to compute the total event counts. Hadronic tops are subjected to top-tagging and possible mistagging \cite{glioti2025flavor} as $b/\bar b$  or $W/Z$/Higgs jets. Dileptonic and semi-leptonic top pairs populate forward and backward bins, where semi-leptonic top pairs with direct $W\to e\nu,\mu\nu$ decays also directly provide the polarimeter. Events containing reconstructed $W\to\tau\nu\to\tau_h\nu$ decays are kept as a separate rate-only category, as described in \ref{App:decay}.

The $\tau$ final states decaying to electrons and muons are not considered here, and hadronic decays are propagated through a decay-mode migration response resolving the $\pi^\pm$, $\rho\to\pi^\pm\pi^0$, one-prong $a_1\to\pi^\pm2\pi^0$, three-prong $a_1\to3\pi^\pm$, and $3\pi^\pm N\pi^0$ with $N\geq1$ categories \cite{cms2020identification}. As a first phenomenological approximation, at the truth level, the $\tau$ decay modes $\pi$, $\rho$, and one-prong $a_1$ modes are assigned corresponding spin-analyzing powers, which are retained only when the decay is reconstructed in the selected categories. The remaining reconstructed hadronic $\tau$ categories contribute rate and, where applicable, forward-backward information, as possible migrations from other event categories are neglected, as detailed in \ref{App:decay}.

After the full response and the light-flavor coarse-graining, the likelihood contains 252 mutually exclusive reconstructed count categories as detailed in \ref{App:obs}. Hemisphere ordering is preserved whenever the reconstructed event contains sufficient charge information to define a particle direction; same-sign and fully charge-blind combinations are kept as rate-only categories rather than being discarded. Mixed-flavor, mistagged, gluon, boson-like, and other reconstructed objects are likewise retained and contribute to the likelihood. The full detector response is thus encoded as

\begin{equation}
      N( \eta)
=
\mathcal L\,\cdot\,A( \eta)\, \cdot\, O_{\rm true},\label{eq:count_vec}
\end{equation}
where the final event count $N(\eta)$ is evaluated using the binned generator-level truth-level production information $O_{\rm true}$ at a luminosity $\mathcal L$, with $A( \eta)$ describing the reconstruction, tagging, decay branching fractions, migrations, and their corresponding nuisance parameters $\eta$. The reconstructed rate information is preserved in migration categories such as mixed-flavor, same-sign,
gluon, boson-like, and other categories for proper normalization. Detector and physics uncertainties are profiled as Gaussian nuisance parameters, including normalization, lepton/$\tau$ efficiencies and charge response, jet/top (mis)tags, flavor-ID response, and correlated $W$ and $\tau$ branching fractions. Details of the nuisance parameterization are given in \ref{App:nuisance}.

\subsection{Test Statistics}

For an Asimov null hypothesis $H_0$~\cite{Cowan:2010js} we build the expected observable vector at the central detector response,
\begin{equation}
\hat N_a=N_a^{H_0}( \eta=0),
\end{equation}
where $a$ labels the reconstructed event bins and $\eta$ denotes the nuisance-parameter vector. For any alternative hypothesis $H_1$, the Poisson log likelihood-ratio statistic detailed in \ref{App:stats} is
\begin{equation}
 q(H_1\mid H_0; \eta)=
 2\sum_a\left[
 N_a^{H_1}( \eta)-
 \hat N_a
 +\hat N_a\ln\frac{\hat N_a}{N_a^{H_1}( \eta)}
 \right]
 + \eta^T \eta. 
 \label{eq:q_stat}
\end{equation}
The Gaussian penalty term $\eta^{\rm T}\eta$  corresponds to the nuisance priors, while the detector response and predicted event yields $N_a^{H_a}(\eta)$ are rebuilt for every value of $\eta$ and we then profile over all nuisance parameters.

It is important to note that at collider energies well below the $Z'$ mass, even after establishing a deviation from SM predictions, the new gauge boson cannot be reconstructed as an on-shell resonance with an identifiable mass and width. In our models, any deviation from SM predictions arises from virtual $Z'$ exchange, including its interference with the SM amplitudes, and the mass and coupling structure are inferred indirectly from their impact on the interference patterns: Changing either the couplings or $M_{Z'}$ modifies the rates, angular information, and polarization-sensitive observables simultaneously, while the nuisance parameters can absorb part of these changes. Consequently, different masses within the same model can remain statistically compatible even though their central predictions are not identical. Moreover, a competing model can partially compensate for differences in its coupling structure by choosing a different mass. Thus, establishing a deviation from the Standard Model does not by itself determine the nature of the underlying $Z'$ boson and allow us to identify a particular BSM hypothesis with a unique $Z'$ mass as the correct theory. We thus consider four scenarios:

\begin{enumerate}
    \item \textbf{Exclusion} --- The null hypothesis $H_0$ is the SM prediction, against which we test $H_1$ with a particular $Z'$ model $i$ at mass $M_i$. This uses a one-sided 95\% threshold.
    \item \textbf{Discovery} --- The SM is the test hypothesis $H_1$ to be ruled out against the given BSM $H_0$ with a one-sided $5\sigma$ significance.
    \item \textbf{Mass resolution} --- For a given BSM $H_0$ with mass $M_i$, a second mass $M_j$ of the same model is used as the test hypothesis $H_1$ to establish the expected two-sided 95\% profile-likelihood confidence set with $M_{Z'}$ as the parameter of interest.
    \item \textbf{Model discrimination} --- Model $i$ with a $Z'$ of mass $M_i$ makes up the null hypothesis $H_0$, whereas a different model $j$ with mass $M_j$ is the test hypothesis $H_1$. We consider a conditional fixed-mass benchmark $M_i=M_j=25$ TeV, and also profile over $M_j$ at the discovery frontier of model $i$. A one-sided 95\% threshold is used in both cases.
\end{enumerate} 

\begin{figure}[t]
    \centering
    \includegraphics[width=\linewidth]{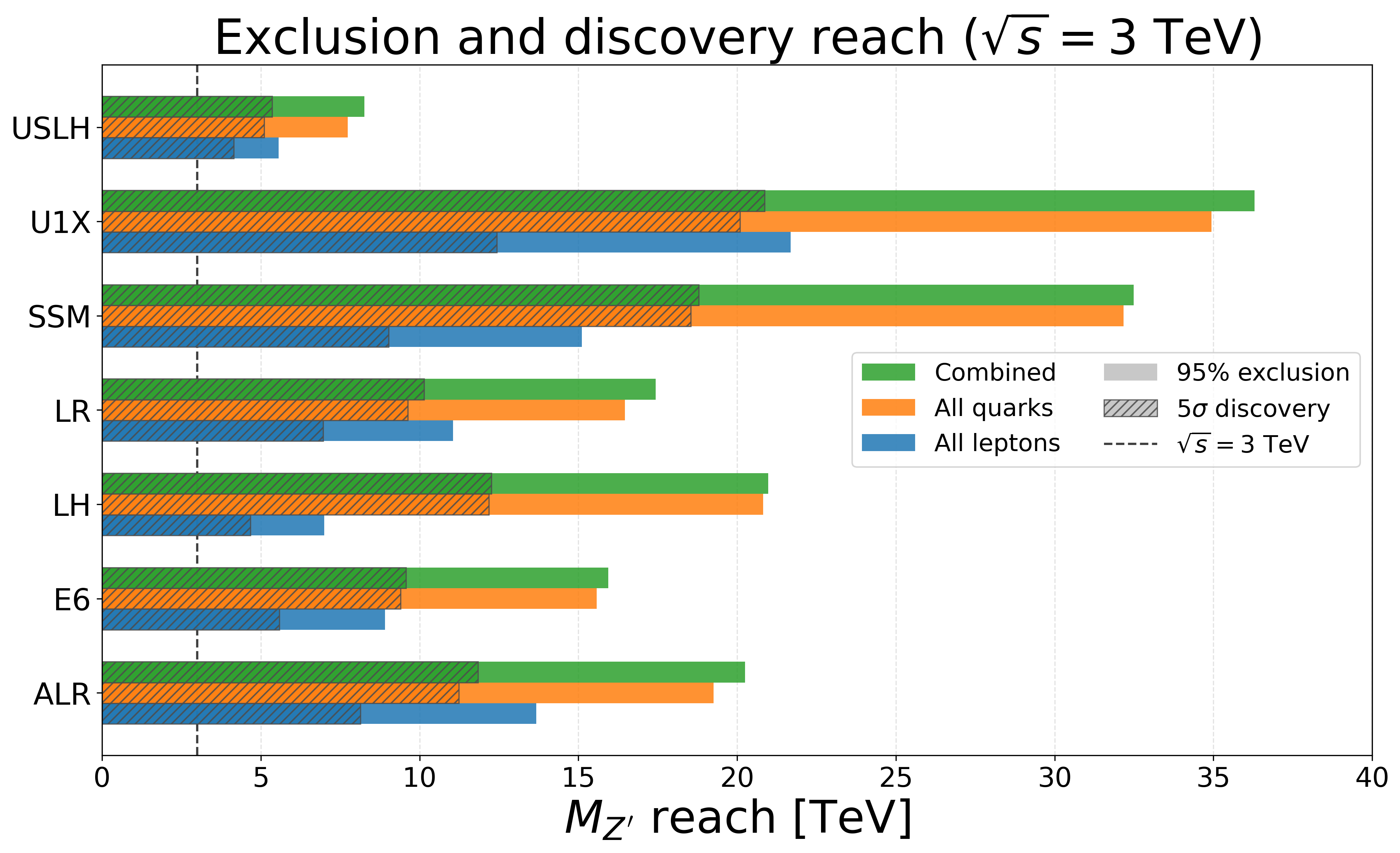}
    \caption{Expected 95\% one-sided exclusion reach (unhatched) and $5\sigma$ discovery reach (hatched) in $M_{Z'}$ for the leptonic, hadronic, and combined observable sets for a $\sqrt{s}=3$ TeV collider. The dark dashed vertical line indicates the collider center-of-mass energy.}
    \label{fig:reach_3TeV}
\end{figure}

The likelihood statistic is evaluated exactly for all pairs of benchmark models as well as for each model with itself and the Standard Model on a discrete grid of extra neutral gauge boson masses. To obtain continuous mass profiles between generated points, the computed profiled test-statistic surface is smoothly interpolated by allowing the decoupling behavior of a heavy off-shell mediator for model discrimination. The profile can therefore choose either a finite-mass realization of the competing model or its decoupled Standard Model limit, without introducing an artificial additional minimum outside the simulated mass range. For the mass resolution, the interpolation is constrained to preserve the exact Asimov condition $q_i(M_i\mid M_i)=0$, and no mass reach or resolution interval is extrapolated beyond the generated mass domain. The continuous intervals obtained in this way are interpolations of the saved likelihood statistic rather than likelihood evaluations performed from newly generated physical predictions at arbitrary masses. They therefore provide the expected continuous statistic and identify the relevant confidence-region crossings with the critical value. 

\section{Results}
\label{sec:results}

\begin{figure}[t]
        \centering
    \includegraphics[width=\linewidth]{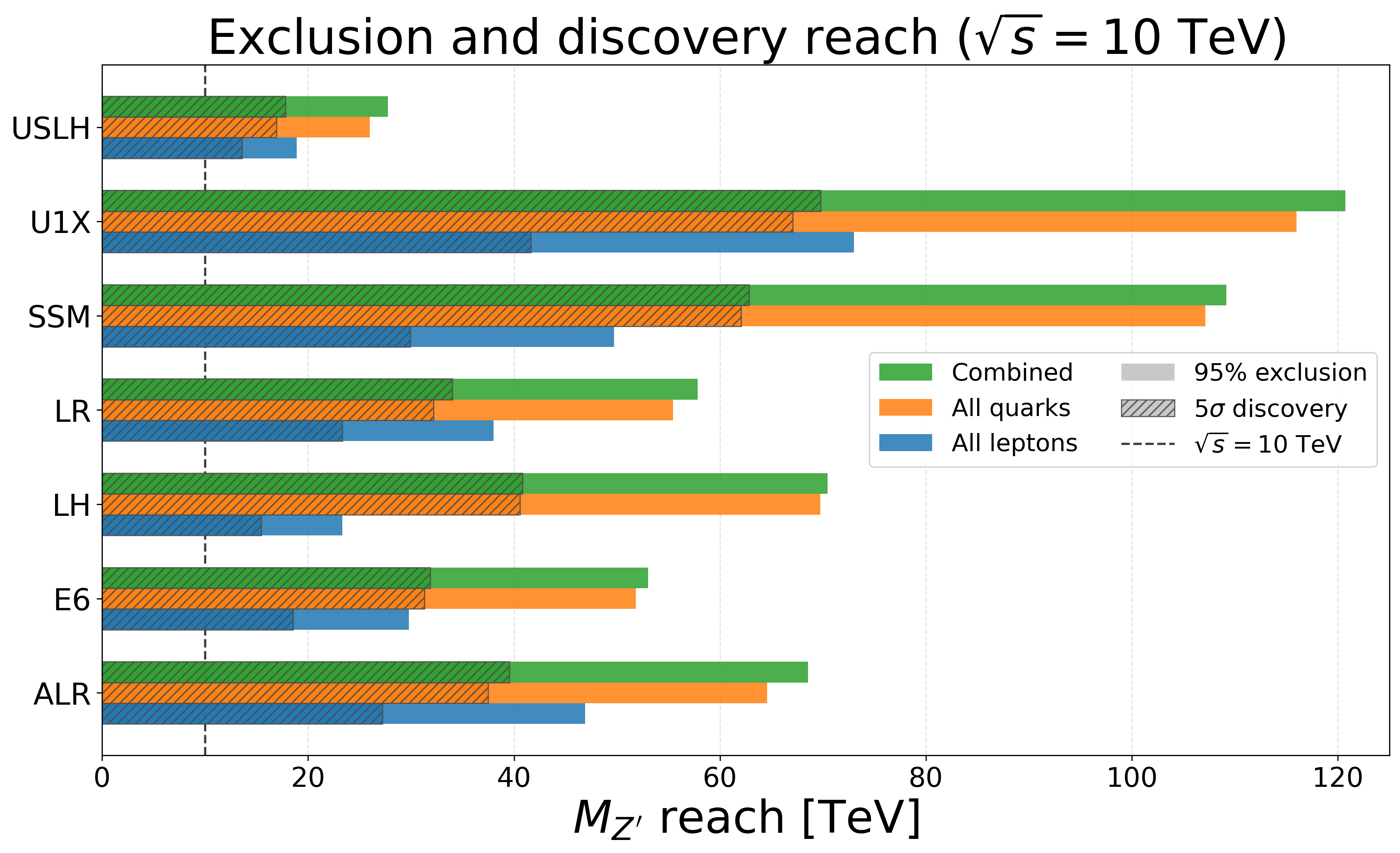}
    \caption{Expected 95\% one-sided exclusion reach (unhatched) and $5\sigma$ discovery reach (hatched) in $M_{Z'}$ for the leptonic, hadronic, and combined observable sets for a $\sqrt{s}=10$ TeV collider. The dark dashed vertical line indicates the collider center-of-mass energy.}
    \label{fig:reach_10TeV}
\end{figure}

In this section, we present our results extending existing exclusion limits, and also probe three distinct questions: whether a $Z'$ boson can be discovered, how precisely its mass can be measured, and whether its coupling structure can be identified.

\subsection{Mass Reach}

The exclusion mass reach uses a one-sided 95\% confidence threshold, whereas the discovery reach is evaluated using a $5\sigma$ requirement with the Standard Model as the test hypothesis. The expected exclusion and discovery reaches obtained from the full profiled Poisson analysis are shown in Fig. \ref{fig:reach_3TeV} and Fig. \ref{fig:reach_10TeV}, for $\sqrt{s}=3$ TeV and $10$ TeV, respectively. The leptonic, hadronic, and combined observable sets are displayed separately in order to show how the sensitivity is distributed between the different final states.

A substantial sensitivity to masses well above the collider center-of-mass energy is obtained for all models except the USLH benchmark with its small gauge couplings. For a 3 TeV collider, the combined 95\% exclusion ranges from approximately 8 TeV for the USLH to over 36 TeV for the $U(1)_X$ model. The SSM --- a standard candle for BSM searches --- also extends its reach to over 32 TeV. This order-of-magnitude reach for the strongest benchmarks also applies to the 10 TeV stage, with the SSM exceeding 100 TeV. The USLH and $U(1)_X$ benchmarks once again span the range with reaches of approximately 28 TeV and 121 TeV, respectively. Decomposing results into sensitivities from leptonic, hadronic, and combined final states also illustrates why the complete analysis benefits from considering all final states. The relative importance of the two sectors is model-dependent because the $Z'$ couplings to leptons and quarks differ between benchmarks. In particular, models such as the SSM with substantial quark couplings obtain considerable information from the hadronic channels, while the leptonic observables remain an important source of sensitivity and angular information across the benchmark set. 

As expected with the more stringent $5\sigma$ threshold, the discovery reaches are lower than the exclusion reaches for each model, but they always remain above the collider energy and significantly so for most models. At $\sqrt{s}=3$ TeV, the $U(1)_X$ and SSM have reaches of almost 21 TeV and 19 TeV, respectively, whereas the USLH model can only probe masses up to 5 TeV. Similarly, at $\sqrt{s}=10$ TeV, the USLH once again has the minimum reach of almost 18 TeV, while we can discover $Z'$ bosons from the SSM and $U(1)_X$ models with masses up to 63 and 70 TeV, respectively. 

The similar ordering of the exclusion and discovery reaches reflects the underlying model dependence of the off-shell $Z'$ contribution. $U(1)_X$ and SSM consistently produce the largest observable deviations and therefore remain accessible furthest into the off-shell regime, whereas USLH gives the smallest reach. The fact that the discovery frontiers remain several times larger than $\sqrt{s}$ demonstrates that the sensitivity is not restricted to direct resonance production but is driven by the interference effects in the measured rates and angular distributions. Including polarization-sensitive observables only makes a sub-percent effect on the projected reaches, as shown in \ref{App:decay}.

\subsection{Mass Resolution}

\begin{figure}[t]
    \centering
    \includegraphics[width=\linewidth]{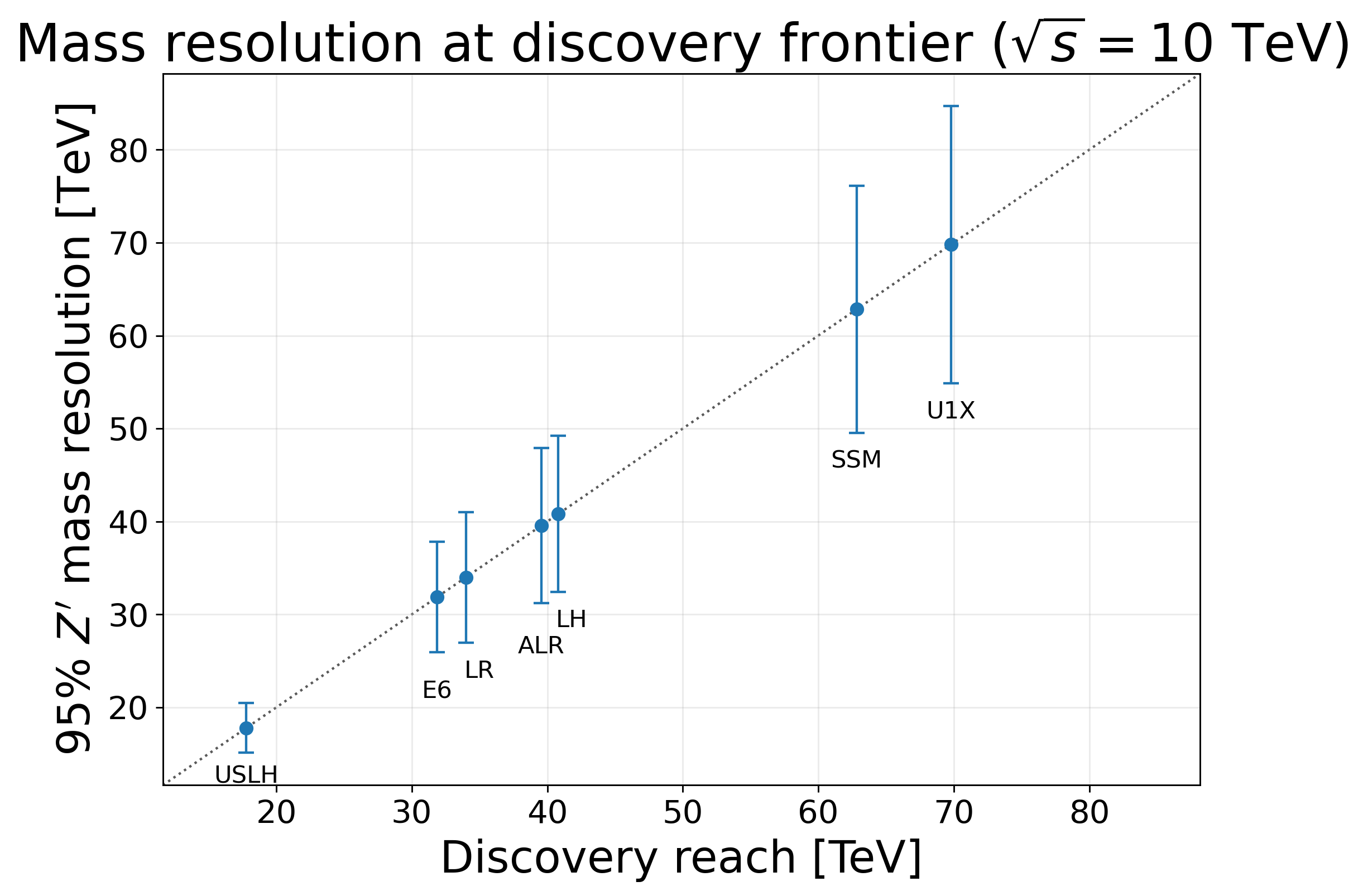}
    \caption{Mass reach and mass-measurement capability at the $5\sigma$ discovery level of each $Z'$ model for a $\sqrt{s}=10$ TeV muon collider. The horizontal axis gives the model-dependent discovery mass, while the vertical axis shows the corresponding 95\% mass resolution.}     
    \label{fig:reach_vs_resolution}
\end{figure}

Once a deviation from the Standard Model has been established, we are also interested in determining the mass of the $Z'$ boson producing the BSM signal. In order to quantify the mass resolution, we calculate the 95\% confidence level for a given mass in a given model. Figure \ref{fig:reach_vs_resolution} summarizes the mass resolution computed at the discovery frontier for each BSM model, all of which achieve a resolution of approximately $15$--$20$\% of their highest discoverable mass. The horizontal coordinate gives the largest $Z'$ mass at which the model remains discoverable from the SM, while the vertical coordinate quantifies the 95\% mass resolution for a given model. It should be noted that this figure compares the models at different truth masses. For models such as the SSM and $U(1)_X$ which have high mass reaches, the resolution is evaluated at the large $Z'$ masses at their respective frontiers. In contrast, the USLH, with its heaviest discoverable $Z'$ being less deeply off-shell, admits a finer mass resolution as the new resonance lies relatively close to the collider energy. Thus, the ability to establish the existence of a heavy $Z'$ extends substantially further in mass than the ability to determine its mass scale precisely.

\subsection{Model Discrimination}

\begin{figure}[t]
    \centering
    \includegraphics[width=\linewidth]{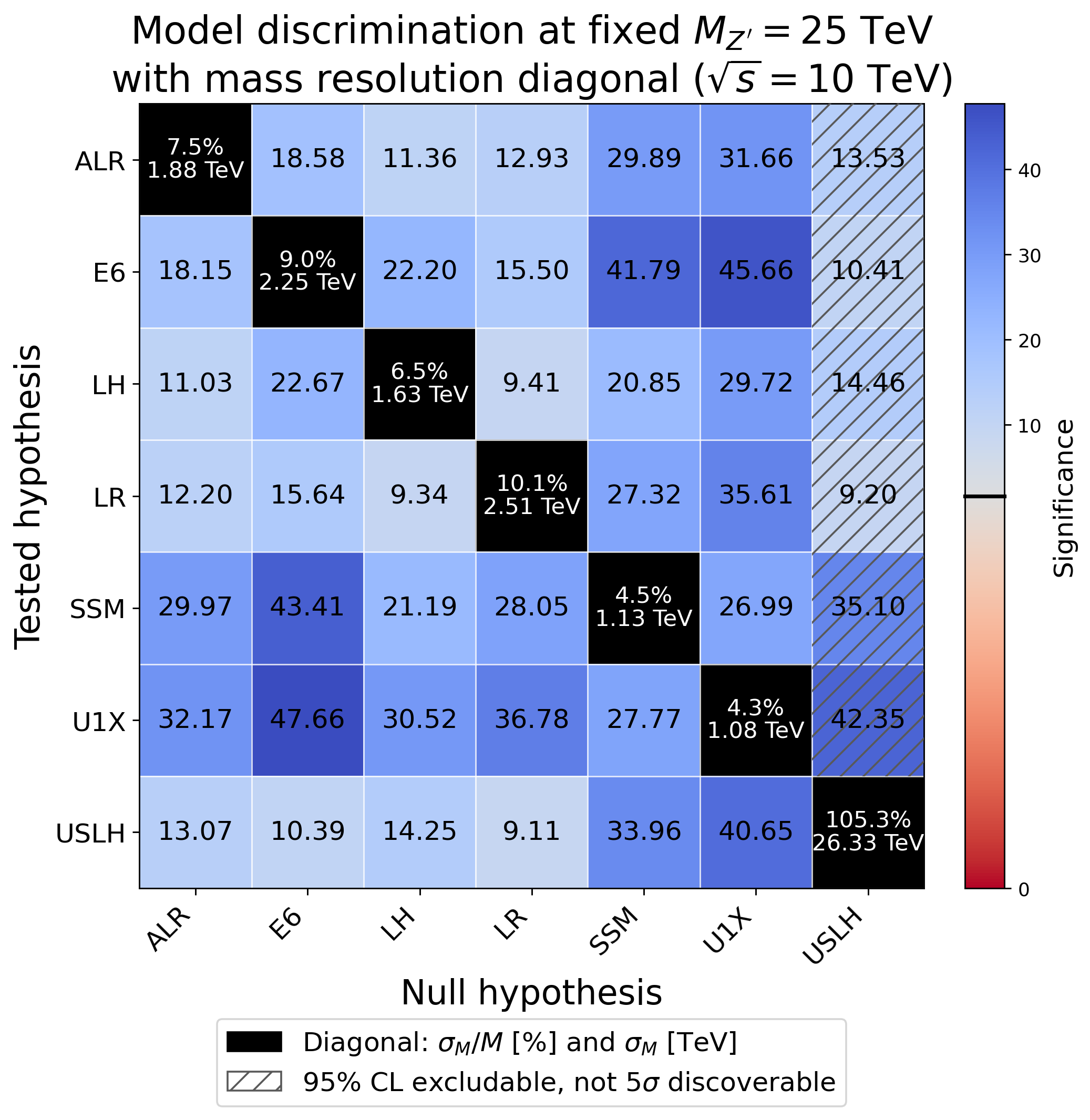}
    \caption{Model discrimination at fixed $M_{Z'}=25$ TeV for a $\sqrt{s}=10$ TeV muon collider. Columns denote the reference model and rows the models the reference model is discriminated against. Off-diagonal entries show the projected significance after profiling the nuisance parameters. Black diagonal cells give the same-model relative and absolute 95\% mass resolution.}
    \label{fig:discrimination_25}
\end{figure}

In addition to determining the existence and mass of a $Z'$ boson causing a deviation from Standard Model predictions, we ask whether the measured pattern of deviations is sufficient to distinguish that model from alternative $Z'$ coupling structures. This question is closely related to that of the mass resolution in the off-shell regime, because both the coupling pattern and the mediator mass determine the magnitude and structure of the observable deviations. To discriminate among models, we first assume the existence of a $Z'$ with mass of 25 TeV, as all models except for the USLH can be discovered at $5\sigma$ at this mass. Each column of Fig.~\ref{fig:discrimination_25} denotes a reference model that is discriminated against the corresponding alternative BSM model in each row at the same $Z'$ mass of 25 TeV. Each non-diagonal square thus shows the significance of the discrimination between the two models. The diagonal shows the mass resolution of the assumed model with a $Z'$ mass of 25 TeV. At this fixed-mass benchmark of 25 TeV, the coupling structure of $U(1)_X$ yields the best mass resolution, whereas USLH is relatively unconstrained. For this benchmark, all models are extremely well separated, and while the USLH can still be excluded, it is beyond the discovery reach. The smallest separations occur among the more similar intermediate-strength models, particularly combinations involving LH, LR, and USLH models, whereas hypotheses involving SSM and $U(1)_X$ generally produce much larger separations. It is interesting to note that the matrix is not exactly symmetric. This is because assuming a model for the null hypothesis fixes the reference values of the observables to that particular model's predictions. For example, LH and LR make different predictions for the event counts, and assuming LH as the reference and trying to discriminate it against LR is not the same as assuming LR as the reference and discriminating it against LH. This applies to all pairs of reference and alternate models. Although the USLH does not show enough deviation from the Standard Model to claim a $5\sigma$ discovery, all models remain distinguishable at this fixed-mass benchmark point. We also note that polarization information is more important for model discrimination than exclusion and discovery. The impact of the polarization information is highest on the LH-ALR discrimination, as summing over the polarimeter-resolved bins for the tops and the $\tau$s decreases the significance by $\sim7$\%, whereas all other model pairs only see a reduction of $1$--$3$\%. 

\begin{figure}[t]
    \centering
    \includegraphics[width=\linewidth]{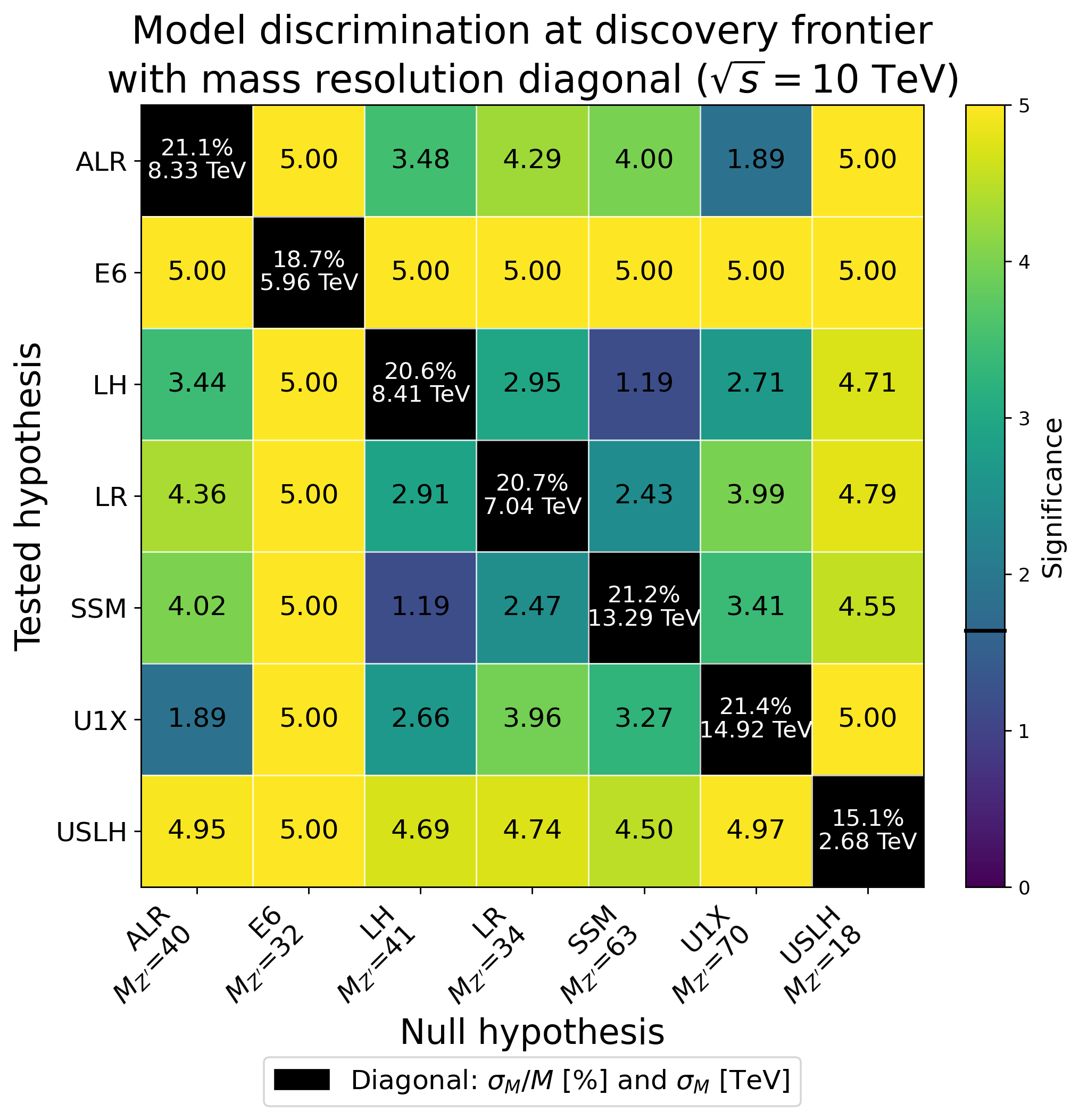}
    \caption{Mass-profiled model discrimination evaluated at the continuous $5\sigma$ discovery frontier of each reference model for a $\sqrt{s}=10$ TeV muon collider. Columns denote the reference model and rows the models the reference model is discriminated against. Off-diagonal entries show the projected significance after profiling the nuisance parameters. Black diagonal cells give the same-model fractional and absolute 95\% mass resolution.}       \label{fig:discrimination_discovery_frontier}
\end{figure}

While Fig. \ref{fig:discrimination_25} represents the discrimination power when the $Z'$ mass is assumed to be known, this is not the most conservative comparison in the off-shell regime, since a competing model can generally obtain a better description of the reference model by shifting its own $Z'$ mass. We therefore also profile the alternative model's mass and evaluate the resulting discrimination at the $5\sigma$ discovery level of each truth model. In Fig. \ref{fig:discrimination_discovery_frontier}, we see that profiling the alternative-model mass substantially weakens the discrimination relative to the fixed-mass benchmark, demonstrating that the mediator mass and coupling structure are partially degenerate when only virtual effects are accessible. Nevertheless, most model pairs remain distinguishable even when the truth hypothesis is evaluated at the largest mass for which it is still discoverable. The maximum significance here is $5\sigma$, as we allow for a decoupling limit for the alternative model, when the SM prediction is closer to the null hypothesis than the competing BSM prediction. The most pronounced ambiguity in the present benchmark set is between the LH and SSM hypotheses --- at their respective discovery frontiers, the mass-profiled significance falls below the one-sided 95\% threshold. By contrast, the remaining model pairs remain separated above the adopted threshold at their discovery frontiers. Both ordered $U(1)_X$ and the ALR pairs lie just above the threshold for discrimination at their respective discovery frontiers, pointing to a phenomenological similarity between their signatures after profiling the propagator mass. 

The comparison between Figs. \ref{fig:discrimination_25} and \ref{fig:discrimination_discovery_frontier} highlights the distinction between discovery, identification, and parameter determination. At a common mass of $25$ TeV, the observable deviations are sufficiently large that both the model identity and the $Z'$ mass can be constrained strongly. Allowing the competing model to choose its own preferred mass further reduces the identification power. Consequently, the discovery of an off-shell $Z'$ can remain possible in regions where neither a precise mass determination nor an unambiguous identification of the underlying gauge structure is guaranteed.

\section{Conclusions}
\label{sec:conclusions}

Extra neutral gauge bosons are ubiquitous in theories beyond the Standard Model, which often include extensions of the SM gauge group arising from GUT-inspired models, models with strong dynamics, gauged flavor models, and while explaining neutrino masses, among others. This study shows that the known longitudinal kinematics and the clean electroweak environment of a muon collider enable precise indirect searches, allowing probes of $Z'$ masses up to 120 TeV with a 10 TeV machine for various benchmark couplings. These are the strictest projected exclusion limits on $Z'$ masses, yielding a 20-fold improvement over current LHC bounds. The discovery reach is also extended to almost 70 TeV for a 10 TeV collider. Differential information in terms of forward-backward counts for all leptonic and hadronic final states is considered, along with conservative uncertainty estimates for tagging and reconstruction, with accompanying systematic nuisance parameters. The top and $\tau$ polarimeters are not seen to provide additional information for the mass reach, but have an impact on the model discrimination. The chiral structure of the BSM couplings thus motivates accurate charge reconstruction for both heavy quarks and charged leptons, as the hadronic observables have substantial contributions.  

Complementary to the exclusion and discovery reaches, we probe the ability of a future muon collider to estimate the mass of the $Z'$ boson belonging to a particular extension and the ability to discriminate between distinct coupling structures arising from various BSM theories. Using benchmark mass points for extra neutral gauge bosons above the 10 TeV collider energy, we also show the impact of the $Z'$ virtuality on the mass resolution as well as the model discrimination. Additionally, we probe the extent to which each model's coupling structure and $Z'$ pole mass can be isolated from other new physics signals coming from the gauge neutral current sector at each model's discovery frontier. The challenges in doing so can be seen in the difficulties to disentangle the SSM and the LH models, or to discriminate between the ALR and the $U(1)_X$ models if the $Z'$ mass is too far above the collider energy.

Our results demonstrate that a high-energy muon collider would provide an ideal environment for searching for new neutral gauge bosons and investigating their properties, offering sensitivity that exceeds both current experimental limits and projected constraints of other future colliders available in the literature by an order of magnitude.

\section*{Acknowledgments}
VB and IML are supported in part by the US DOE under Award No DE-SC0024673. The work of KM and JRR is partially supported by the National Science Centre (Poland) under the OPUS research project no. 2021/43/B/ST2/01778. KM acknowledges the support of the Deutsche Forschungsgemeinschaft under grant 396021762 - TRR 257. JRR acknowledges the support of the Deutsche
Forschungsgemeinschaft (DFG, German Research Association) under
Germany's Excellence Strategy-EXC 2121 ``Quantum Universe''-390833306. This work
has also been funded by the Deutsche Forschungsgemeinschaft (DFG,
German Research Foundation) -- 491245950. Furthermore, we acknowledge support from
the COMETA COST Action CA22130. Data to reproduce the figures are available upon request.

\appendix

\section{Muon t-channel Divergence}
\label{App:tchannel}

\begin{figure}[t]
    \centering
    \includegraphics[width=\linewidth]{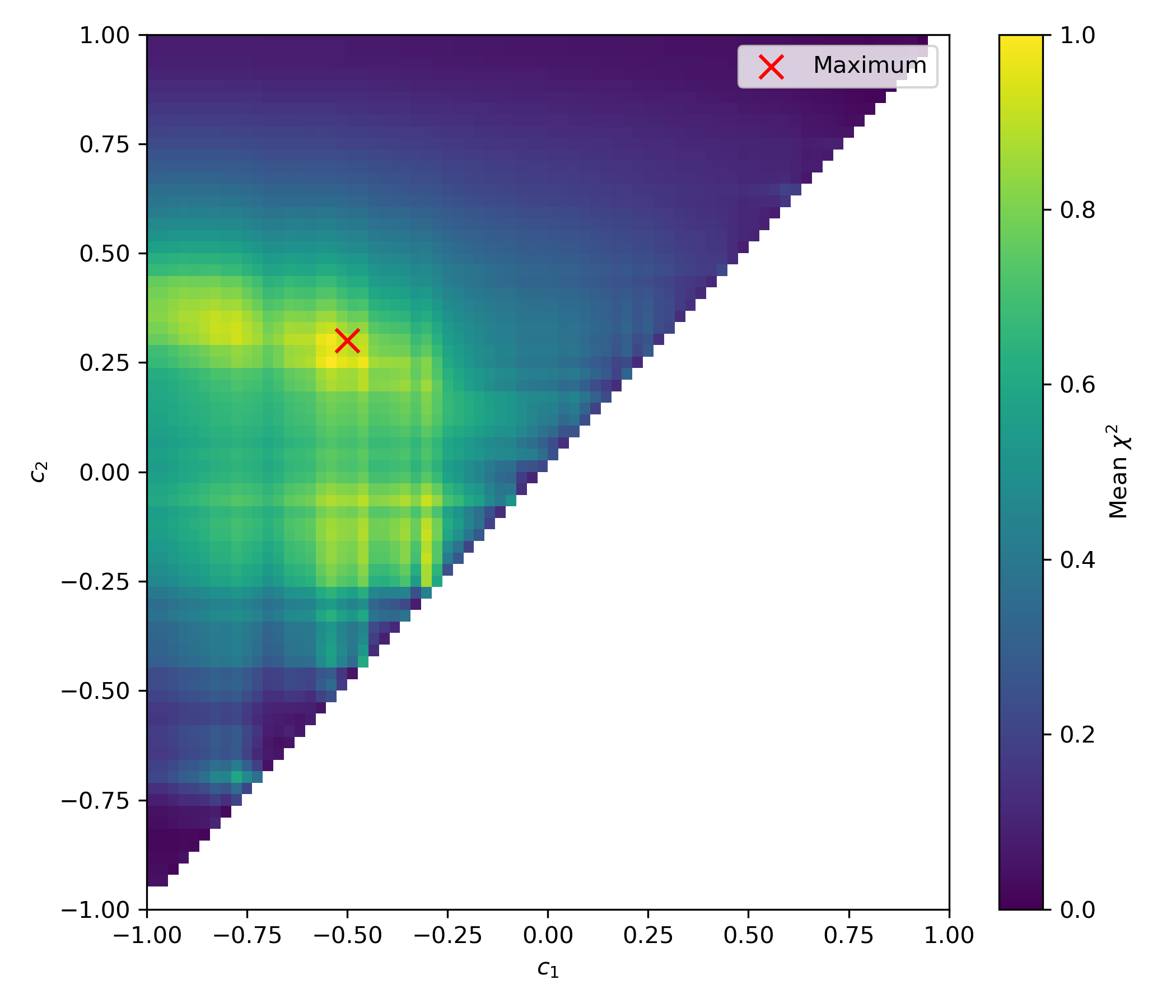}
    \caption{For the Bhabha process, $\mu^+\mu^- \to \mu^+\mu^-$,  the mean Gaussian $\chi^2$ for the two boundaries $c_1$ and $c_2$ of the cut window (cf. text for details) across all scan points.}
    \label{fig:mu_cuts}
\end{figure}

The inclusion of muon final states requires careful consideration of the t-channel diagram in Fig. \ref{fig:fd-t}, as it contains a genuine forward divergence from the $\gamma$ propagator, with the differential cross section scaling as

\begin{equation}
    \frac{d\sigma}{d\cos{\theta}}\propto\frac{1}{\left(1-\cos{\theta}\right)^2},
\end{equation}
which diverges for $\theta\to0$. Since the events in the forward region of the detector are dominated by the photon t-channel contribution, selecting all events for the muon final states would be detrimental to discriminating between the SM and any BSM model since they both contain the photon-induced forward divergence. Thus, for optimal exclusion, this study only selects muon events lying within an angular region described by $c_1\leq\cos{\theta}\leq c_2$, where $c_1=-0.5$ and $c_2=0.3$ are the optimal cuts obtained by scanning over the entire grid shown in Fig. \ref{fig:mu_cuts} and selecting the bounds with the maximum average $\chi^2$ across all model parameters and mass points to mitigate model-dependent biases. 

\section{Full Vector of Observables}
\label{App:obs}

The generator-level information is organized into the 22-component truth
vector for one fermion in the final-state pair defined in Sec. \ref{sec:observables}. At fixed detector and decay
parameters, the reconstructed prediction is obtained by forward folding,
\begin{equation}
     N( {\eta})
    =
    \mathcal{L}\,
    n( {\eta})\,
    A( {\eta})\,
     {O}_{\rm true},
\end{equation}
where $n( {\eta})$ is the common normalization factor and
$A( {\eta})$ contains the reconstruction, tagging, decay, and
migration response that creates the 252 bins with all pairs of final states, as elaborated later in this section. At the central response point,
\begin{equation}
    A(\eta=0) \in \mathbb{R}^{252\times 22}.
\end{equation}

Prompt reconstructed lepton categories are represented by
\begin{equation}
    \mathcal{R}_{\ell}
    =
    \{e^-,e^+,\mu^-,\mu^+\},
\end{equation}
with corresponding reconstruction and flavor tagging efficiencies obtained from dedicated muon-collider full-detector simulations \cite{andreetto2026music, bell2025maia, MuonCollider:2022ded} that account for the high beam-induced background (BIB) from decaying muons, and present charge tagging efficiencies \cite{aaboud2019electron}.
For quarks, the detector response is first evaluated in the full signed
jet-origin basis
\begin{equation}
    \mathcal{R}^{\rm fine}_{q}
    =
    \{b,\bar b,c,\bar c,s,\bar s,u,\bar u,d,\bar d,g\}.
\end{equation}
The full flavor-dependent response, informed by CEPC \cite{liang2024jet} and ILD \cite{suehara2026jet} full-detector simulations, is retained at this stage due to the lack of dedicated muon-collider studies. Only after
the response has been applied are the reconstructed light-flavor labels
coarse-grained according to
\begin{equation}
    u,\bar u,d,\bar d,s,\bar s,c,\bar c
    \longrightarrow q .
\end{equation}
Consequently, the $u,d,s,c$ production channels remain independent at truth
level and keep their distinct mistag and migration probabilities, while, as a conservative assumption,
their final reconstructed light-flavor and charge information is not used.

The remaining reconstructed hadronic labels consist of signed $b/\bar b$,
the inclusive charge-blind light-quark category $q$, gluons, leptonic and hadronic top
classes, reconstructed hadronic-$\tau$ decay modes \cite{cms2020identification}, tops faking bosonic signals, and other outcomes. The labels conventionally
written $t_\ell$ and $t_h$ denote leptonic and hadronic top decay classes,
respectively (not to be confused with top helicity).

A reconstructed pair preserves forward/backward information whenever its
particle-antiparticle orientation can be assigned. Opposite-sign
pairs, as well as a signed object paired with a charge-blind object such as
$q$, therefore preserve hemisphere ordering. If both reconstructed objects
are particle-like, both are antiparticle-like, or both are charge-blind,
there is no unique orientation and the two hemisphere assignments are
combined into a single rate-only category.

After the full reconstruction and light-flavor coarse-graining, the
likelihood contains
\begin{equation}
    N_{\rm obs}=252
\end{equation}
mutually exclusive count categories. These comprise 8 prompt-lepton pair
bins, 145 generic hadronic/top/$\tau$ pair bins, 1 dedicated rate-only top--$\tau$ category, 2 $\times$ 13 top-polarimeter bins, and 2 $\times$ 36 $\tau$-polarimeter bins (for both polarimeter signs). Polarimeter events enter
exactly one of the corresponding sign bins and are not duplicated in an
ordinary reconstructed-pair bin.

Mixed-flavor, same-sign, reconstructed-gluon, tops faking bosonic signals, and
other such outcomes are retained in the likelihood rather than being
discarded. They are predicted independently for the SM and BSM hypotheses
through the same forward response.

For the quark response, a separate hadronic reconstruction/acceptance
efficiency \cite{MuonCollider:2022ded}
\begin{equation}
    \epsilon_{\rm had,reco}=0.95
\end{equation}
is applied before flavor classification and is held fixed in the baseline
analysis. For non-gluon quark jets, the fake-top \cite{glioti2025flavor} and fake-$\tau$ branches
are treated as mutually exclusive with the ordinary flavor-classification
branch, with central probabilities
\begin{equation}
    P(q\rightarrow t)=0.04,
    \qquad
    P(q\rightarrow\tau_h)=0.09 .
\end{equation}
Quark jets entering the fake-$\tau$ branch are assigned to a generic
'other' category and do not acquire polarization information.

Contrary to previous LEP studies, neutral-$B$ oscillations are not introduced through an additional
multiplicative $(1-2\bar\chi)$ dilution, where the $b$ charge is tagged through charged lepton decays \cite{buskulic1996measurement}. Instead, the signed $b/\bar b$ response is
taken directly from the inclusive jet-origin response matrix, which already
contains the reconstructed charge migration of the hadronized and simulated
sample. Applying an additional mixing dilution would therefore double-count the charge-response loss.

Except for the explicit top forward/backward orientation response discussed
in  \ref{App:decay}, the two reconstructed hemispheres are treated
as conditionally independent,
\begin{equation}
    P(r_i,r_j\mid a,b)
    =
    P(r_i\mid a)\,
    P(r_j\mid b).
\end{equation}

\section{Top and $\tau$ Decay Channels}
\label{App:decay}

The top and $\tau$ channels require an explicit decay treatment because they
provide both rate and final-state polarization information. In both cases
only the helicity of the particle in the produced pair is preserved:
the top helicity is used for $t\bar t$, while the $\tau^-$ helicity is used
for $\tau^-\tau^+$. The antitop and $\tau^+$ spins are marginalized.

\subsection{Top-quark response}

The direct leptonic top class contains only
\begin{equation}
    W\rightarrow e\nu,\mu\nu ,
\end{equation}
while $W\rightarrow\tau\nu$ is treated separately. The non-$\tau$ top-pair
sample is divided into the four decay topologies
\begin{equation}
    t_h\bar t_h,\qquad
     t_\ell\bar     t_h,\qquad
        t_h\bar  t_\ell,\qquad
    t_\ell\bar t_\ell,
\end{equation}
where $\ell/h$ denote direct leptonic/hadronic top decay classes.

A successfully reconstructed hadronic top is identified as a signed
hadronic-top candidate with conditional efficiency
\begin{equation}
    \epsilon_{t{\rm -tag}}=0.60.
\end{equation}
A fraction of failed hadronic-top tags is reconstructed as a $b/\bar b$-like
object \cite{glioti2025flavor},
\begin{equation}
    r_{t\rightarrow b,{\rm fail}}=0.75,
\end{equation}
while the remainder is assumed to be misreconstructed as gauge bosons. The
$b/\bar b$ component uses the same signed bottom response as ordinary
bottom jets.

The forward/backward assignment of reconstructed top events is described by
a decay-class-dependent orientation response,
\begin{equation}
\begin{pmatrix}
N_F^{(c),{\rm reco}}\\
N_B^{(c),{\rm reco}}
\end{pmatrix}
=
\begin{pmatrix}
\omega_c & 1-\omega_c\\
1-\omega_c & \omega_c
\end{pmatrix}
\begin{pmatrix}
N_F^{(c)}\\
N_B^{(c)}
\end{pmatrix},
\end{equation}
with the baseline choices
\begin{equation}
    \omega_{HH}=0.80,
    \qquad
    \omega_{HL/LH}=1.00,
    \qquad
    \omega_{LL}=0.50.
\end{equation}
These parameters are fixed assumptions rather than profiled nuisance
parameters \cite{Devetak_2011, ikematsu2010feasibilitystudyforwardbackwardasymmetry}.

Only the topology in which the top undergoes a direct $e/\mu$ semileptonic
decay and the antitop decays hadronically is used as a top polarimeter. For
\begin{equation}
    x=\cos\theta_\ell^*
\end{equation}
in the top rest frame, the simplified decay law for a top with helicity
$h=\pm1$ is
\begin{equation}
    \frac{1}{\Gamma}\frac{d\Gamma}{dx}
    =
    \frac{1}{2}(1+\kappa_\ell h x),
    \qquad
    \kappa_\ell=1 .
\end{equation}
The continuous distribution is reduced to two sign bins,
\begin{equation}
    P(x>0\mid h)=\frac12+\frac{h}{4},
    \qquad
    P(x<0\mid h)=\frac12-\frac{h}{4}.
\end{equation}
The opposite semileptonic assignment is kept for rate and
forward/backward information but does not provide a polarimeter in the
baseline model. The $hh$ and $\ell\ell$ classes likewise carry no explicit top
polarization information.

Top-pair events in which at least one $W$ produces a reconstructed hadronic
$\tau$ are removed from the above classes and placed in a dedicated
rate-only category. For one $W$ leg,
\begin{equation}
    p_{W\rightarrow\tau_h}^{\rm reco}
    =
    {\cal B}(W\rightarrow\tau\nu)\,
    {\cal B}_{\tau,{\rm had}}\,
    \epsilon_{\tau,{\rm reco}},
\end{equation}
and the event-level visible fraction is
\begin{equation}
    f_{t\bar t,\tau}^{\rm vis}
    =
    1-
    \left(
    1-p_{W\rightarrow\tau_h}^{\rm reco}
    \right)^2 .
\end{equation}
No forward/backward or polarization information is extracted from this
category.

\subsection{$\tau$-lepton response}

\begin{figure}[t]
    \centering
    \includegraphics[width=\linewidth]{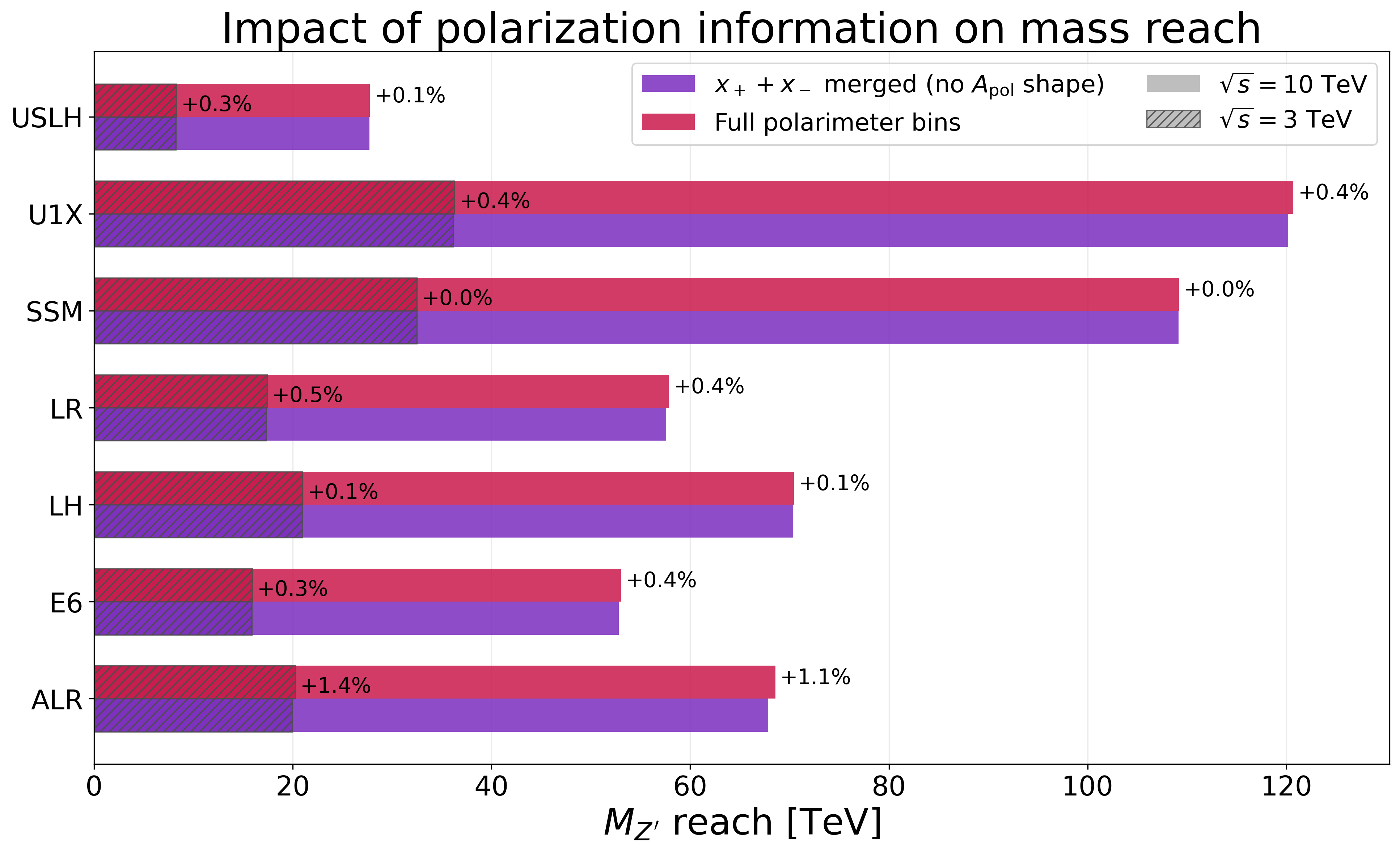}
    \caption{Impact of summing over polarimeter bins and preserving only forward-backward directionality for the semileptonic top pairs and hadronic $\tau$ jets on the exclusion reach.}
    \label{fig:polarimeter}
\end{figure}

The $\tau$ decay truth partition \cite{abramowicz2017higgs, vallahiggs} is
\begin{equation}
    \left\{
    \pi,
    \rho,
    a_1^{\rm 1pr},
    a_1^{\rm 3pr},
    3\pi^\pm X\pi^0,
    \tau_{\rm had,other},
    \tau_e,
    \tau_\mu
    \right\},\label{eq:tau_decay}
\end{equation}
where
\begin{equation}
\rho\equiv\pi^\pm\pi^0,
\qquad
a_1^{\rm 1pr}\equiv\pi^\pm2\pi^0,
\qquad
a_1^{\rm 3pr}\equiv\pi^\pm\pi^\mp\pi^\pm .
\end{equation}
Only the $\pi$, $\rho$, and the one-prong $a_1^{\rm 1pr}$ modes carry explicit polarization
information, with analyzing powers
\begin{equation}
    \alpha_\pi=1,
    \qquad
    \alpha_\rho=0.46,
    \qquad
    \alpha_{a_1^{\rm 1pr}}=0.021.
\end{equation}
For a truth mode $m\in\{\pi,\rho,a_1^{\rm 1pr}\}$ and $\tau^-$ helicity
$h=\pm1$,
\begin{equation}
    P(x>0\mid h,m)
    =
    \frac12+\frac{\alpha_m h}{4},
    \qquad
    P(x<0\mid h,m)
    =
    \frac12-\frac{\alpha_m h}{4}.
\end{equation}

The hadronic decay mode is then passed through the six-class
migration response \cite{cms2020identification} accounting for all hadronic modes listed in \eqref{eq:tau_decay}.
The above response is treated as conditional on a reconstructed
hadronic-$\tau$ candidate and is therefore supplemented by a separate
inclusive reconstruction/selection efficiency \cite{abramowicz2017higgs, vallahiggs}
\begin{equation}
    \epsilon_{\tau,{\rm reco}}=0.60.
\end{equation}
Failure of this reconstruction is treated as event loss.

The inclusive $3\pi^\pm X\pi^0$ truth category is mapped to the three-prong-plus-neutral
response row as a proxy for the inclusive category, while the residual
hadronic truth class is mapped to the ``other'' response row. The
migration matrix itself is held fixed. 

As a first approximation, polarimeter information is assigned according to the truth decay mode, not according to the reconstructed label. Thus, true $\pi$, $\rho$, or $a_1^{\rm 1pr}$ decays retain their corresponding analyzing power if reconstructed in one of the selected one-prong categories, while three-prong or residual truth modes do not acquire polarization information merely by migrating into such a label. The factorization approximation
\begin{equation}
    P(r,x\mid m,h)
    =
    P(r\mid m)\,
    P(x\mid m,h)
\end{equation}
is used for truth modes carrying a polarimeter. The $a_1^{\rm 3pr}$, $3\pi^\pm X\pi^0$, and residual hadronic modes contribute rate and tagging information but no explicit polarization analyzer. Direct leptonic
$\tau$ decays are considered in the branching-fraction partition but are not
reconstructed in the present hadronic-$\tau$ analysis.

While all results presented in this study utilize the polarimeter bins described here, we also probe the impact of the polarization information on the exclusion reach for each model in Fig. \ref{fig:polarimeter}. Summing over the polarimeter bins to only preserve the directional information does not cause a substantial reduction in the mass reach of most models, which is consistent with the high systematic uncertainties, low spin analyzing power for the dominant $\tau$ decay channels, and restricted top-antitop pair topologies. Accounting for the antiparticle polarization requires careful treatment of the spin correlations, which is left for future study. It is interesting to note, however, that the polarimeter already makes a non-negligible contribution to model discrimination, with up to a 7\% increase in the significance for some models.

\section{Nuisance Parametrization}
\label{App:nuisance}

\begin{figure}[t]
    \centering
    \includegraphics[width=\linewidth]{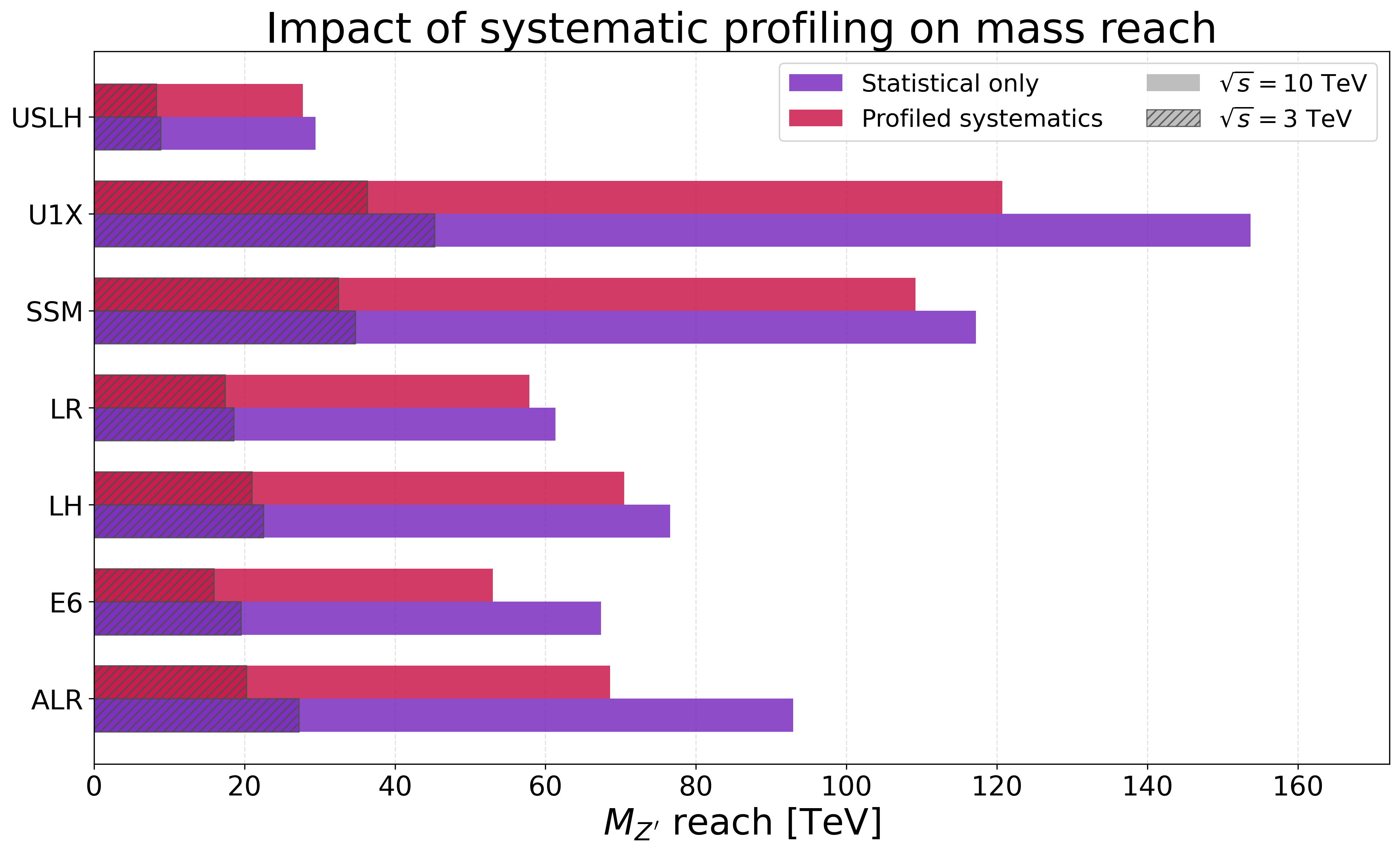}
    \caption{Comparisons between the exclusion reach considering only statistical uncertainties and the reduction after allowing for profiled nuisances parameterizing the detector response to absorb some of the deviations from the SM prediction}
    \label{fig:systematics}
\end{figure}

The exact Poisson likelihood profiles
\begin{equation}
    N_\eta=24
\end{equation}
independent unit-Gaussian nuisance coordinates. These nuisances can accommodate small deviations from the Standard Model predictions and greatly reduce the mass reach obtained after only allowing for statistical uncertainties, as seen in Fig. \ref{fig:systematics}. For an independently varied
physical parameter, relative uncertainties are implemented as
\begin{equation}
    p(\eta)=p_0(1+s\eta),
\end{equation}
while absolute uncertainties use
\begin{equation}
    p(\eta)=p_0+s\eta .
\end{equation}
Direct probability parameters are restricted to their physical ranges during
the minimization.

The baseline nuisance parameters are summarized in
Table \ref{tab:nuisances} along with reference values motivating them, where available. 

\begin{table*}[t]
\centering
\small
\renewcommand{\arraystretch}{1.15}
\begin{tabular}{p{0.48\textwidth}cc}
\hline
Nuisance & Central value & $1\sigma$ variation \\
\hline
Global normalization & 1 & $0.2\%$ relative \cite{smiljanic2022systematic} \\

Electron efficiency & 0.85 \cite{andreetto2026music} & $2\%$ relative \cite{cms2023measurement} \\
Muon efficiency & 0.80 \cite{andreetto2026music} & $2\%$ relative \cite{cms2023measurement} \\

Electron charge-flip probability & 0.05 \cite{aaboud2019electron} & 0.01 absolute \\
Muon charge-flip probability & 0.20 \cite{andreetto2026music} & 0.02 absolute \\

Hadronic-$\tau$ reconstruction/selection efficiency
    & 0.60 \cite{abramowicz2017higgs, vallahiggs} & $10\%$ relative \\

Quark-jet $\rightarrow\tau_h$ fake probability
    & 0.09 \cite{abramowicz2017higgs} & $20\%$ relative \\

Hadronic-top tag efficiency
    & 0.60 \cite{glioti2025flavor} & $10\%$ relative \\

Quark-jet $\rightarrow t$ fake probability
    & 0.04 \cite{glioti2025flavor} & $25\%$ relative \\

Failed-top $\rightarrow b$ fraction
    & 0.75 \cite{glioti2025flavor} & $20\%$ relative \\

$b,c,s,u,d$ identification-strength scales $S_f$
    & 1 & $2,5,10,15,15\%$ relative \\

$b/\bar b$ conditional charge-response scale
    & 1 & $10\%$ relative \\

${\cal B}(\tau\rightarrow3p0n)$
    & 0.0902 \cite{ParticleDataGroup:2026mpi} & 0.0005 absolute \cite{ParticleDataGroup:2026mpi} \\

${\cal B}(\tau\rightarrow3pXn)$
    & 0.0529 \cite{ParticleDataGroup:2026mpi} & 0.0005 absolute \cite{ParticleDataGroup:2026mpi} \\

$W$ leptonic branching fractions
    & PDG 2026 \cite{ParticleDataGroup:2026mpi} & correlated covariance \cite{ParticleDataGroup:2026mpi} \\

$\tau$ one-prong branching fractions
    & PDG 2026 \cite{ParticleDataGroup:2026mpi} & correlated covariance \cite{ParticleDataGroup:2026mpi} \\
\hline
\end{tabular}
\caption{Profiled nuisance parameters in the baseline likelihood. The five
flavor-identification strengths and the correlated branching-fraction
groups correspond to multiple independent nuisance coordinates, giving
24 coordinates in total.}
\label{tab:nuisances}
\end{table*}

\begin{figure}[t]
    \centering
    \includegraphics[width=\linewidth]{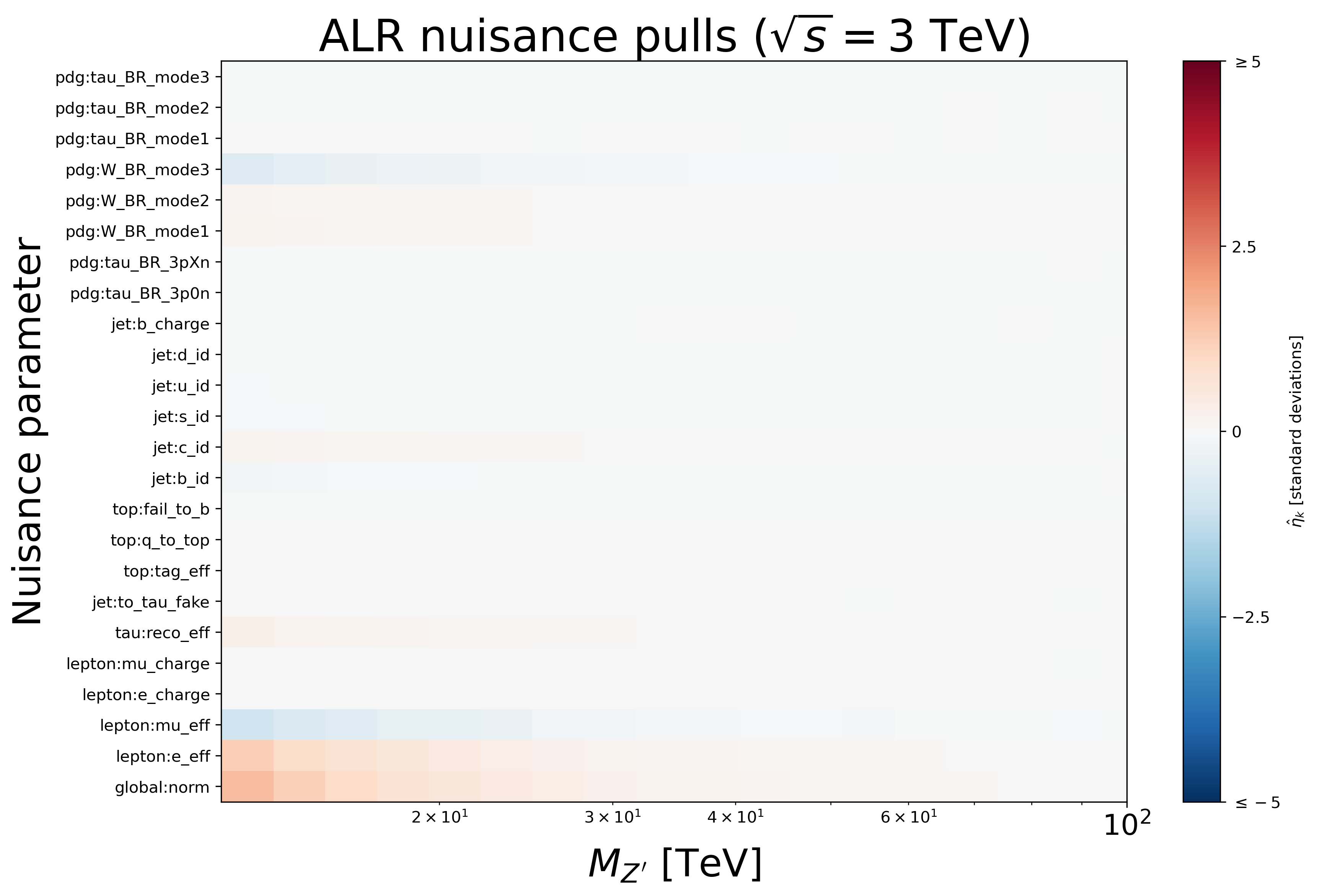}
    \caption{The nuisance pulls at each generated mass point for the ALR model at a 3 TeV collider.}
    \label{fig:eta_hat_3}
\end{figure}

For a quark flavor $f$, the signed jet-origin response is decomposed into
an identification strength
\begin{equation}
    S_f
    =
    P(f\ {\rm or}\ \bar f\mid f_{\rm true})
\end{equation}
and a conditional wrong-sign probability
\begin{equation}
    w_f
    =
    P(
    {\rm wrong\ sign}
    \mid
    {\rm identified\ as}\ f/\bar f
    ).
\end{equation}
The identification strengths for all five flavors
$f=b,c,s,u,d$ are varied. Their $1\sigma$ relative widths are $
    (2,5,10,15,15)\%$,
respectively. When $S_f$ is varied, the remaining non-$f/\bar f$ probability
in that response row is rescaled proportionally so that the row remains
normalized. These widths are analysis priors that are significantly more conservative than systematic differences between reported tagging efficiencies across the different detector studies \cite{liang2024jet, suehara2026jet} informing the central value. 

\begin{figure}[t]
    \centering
    \includegraphics[width=\linewidth]{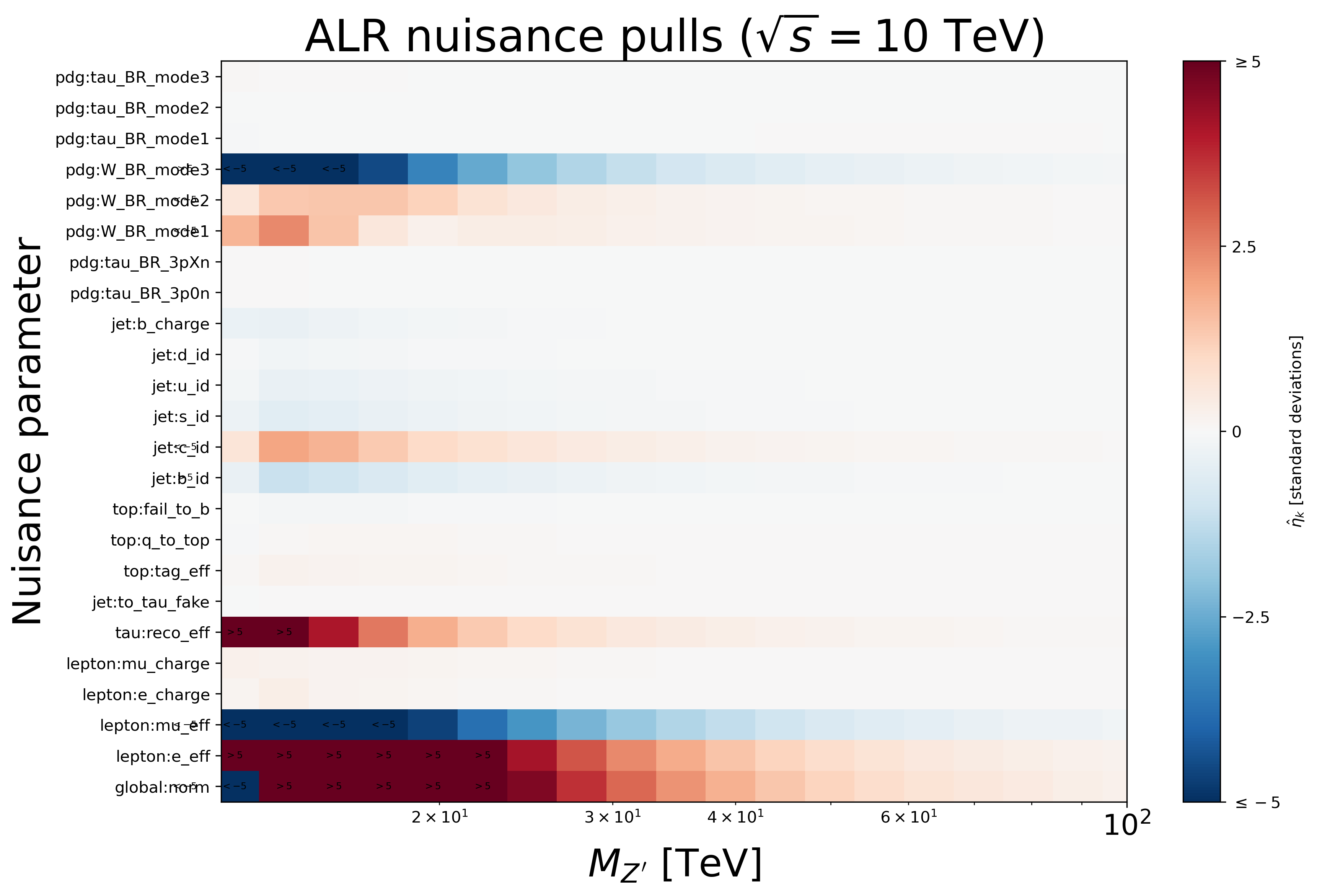}
    \caption{The nuisance pulls at each generated mass point for the ALR model at a 10 TeV collider.}
    \label{fig:eta_hat_10}
\end{figure}

Only the $b/\bar b$ conditional charge response is independently varied.
The corresponding $c,s,u,d$ charge-response scales are fixed because the
final reconstructed particle/antiparticle labels for those flavors are
coarse-grained into the common charge-blind label $q$. Their
identification-strength nuisances remain relevant because they change the
migration probability between the inclusive $q$ category and reconstructed
$b/\bar b$, gluon, top-fake, and other outcomes. 

\begin{figure}[t]
    \centering
    \includegraphics[width=0.9\linewidth]{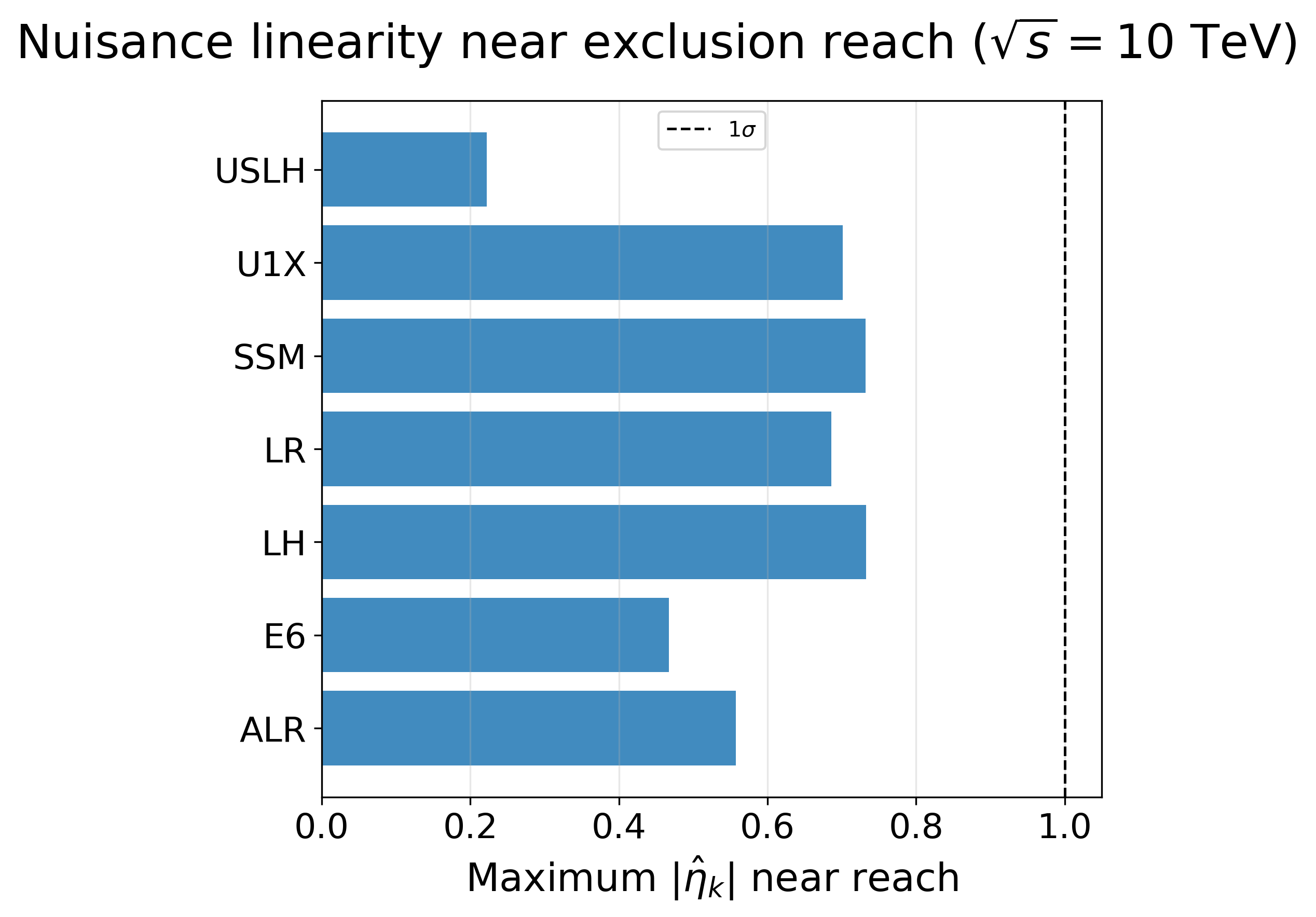}
    \caption{The maximum nuisance pull near the exclusion mass reach for each model for a 10 TeV collider. Pulls under unit standard deviation show that a Gaussian approximation is valid.}
    \label{fig:eta_all_models}
\end{figure}

\begin{figure}[t]
    \centering
    \includegraphics[width=\linewidth]{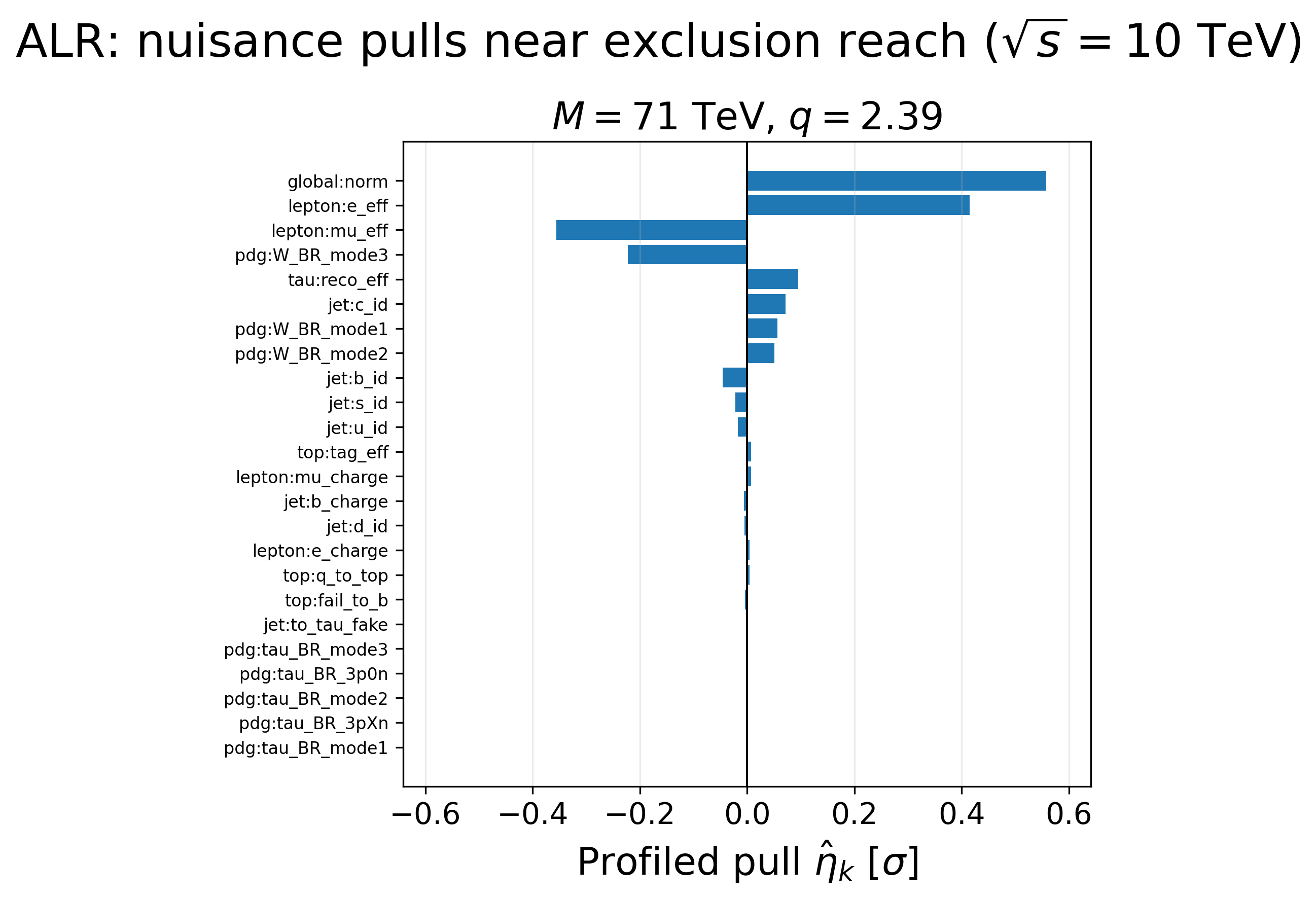}
    \caption{The strength of each nuisance pull for the ALR benchmark at its exclusion reach point for a 10 TeV collider.}
    \label{fig:eta_reach}
\end{figure}

Figures \ref{fig:eta_hat_3} and \ref{fig:eta_hat_10} show the variation in the nuisance pulls for the ALR model with the $Z'$ mass for 3 and 10 TeV muon-collider stages, respectively. For the 3 TeV case, the nuisance pulls are always well behaved, but they have large deviations in the lower masses for the 10 TeV case, where the resonance mass is close to the collider energy. In this parameter space, a Gaussian approximation does not hold as we see large deviations near the $Z'$ pole. However, the strength of the nuisance pulls does reduce for higher masses, and working in the Gaussian limit is permitted near the mass reach for all models as seen in Fig. \ref{fig:eta_all_models}. Figure \ref{fig:eta_reach} shows the strength of each individual nuisance pull at the exclusion reach of the ALR model, showing that the global luminosity normalization and the lepton tagging efficiencies mask the deviations from the SM prediction.

\begin{figure}[t]
    \centering
    \includegraphics[width=\linewidth]{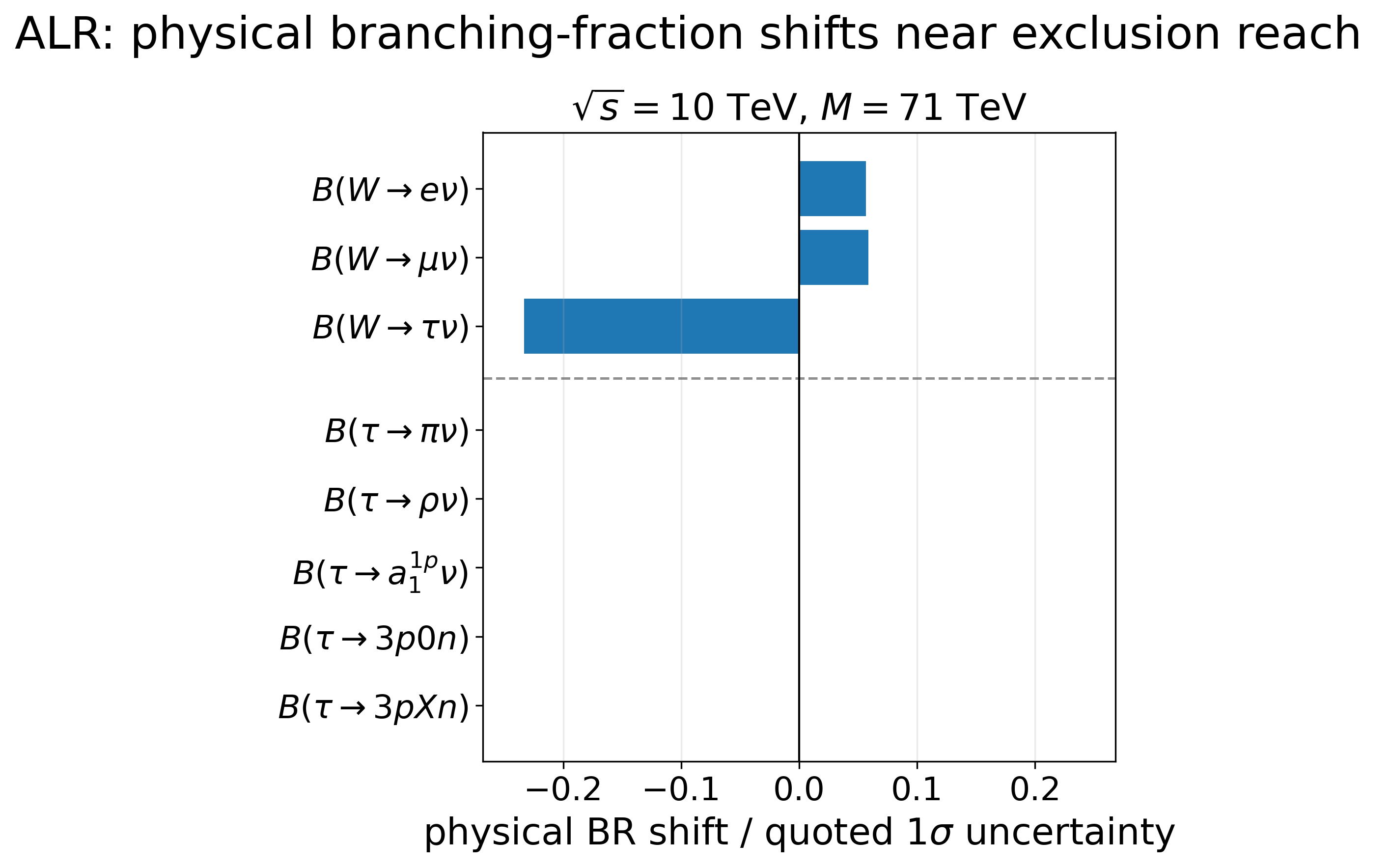}
    \caption{Nuisance pulls translated to physical branching fraction shifts. The $\tau^\pm/W^\pm$ branching fractions are allowed to adjust to accommodate deviations from the SM prediction.}
    \label{fig:BR_shifts}
\end{figure}

Correlated branching-fraction uncertainties are implemented using Cholesky
coordinates. For a physical covariance matrix
\begin{equation}
    C=L\,L^T,
\end{equation}
independent standard-normal nuisance coordinates
$  z\sim{\cal N}(  0,I)$ generate physical shifts through
\begin{equation}
    \delta  B=L  z,
    \qquad
      B=  B_0+L  z.
\end{equation}
This gives for the covariance matrix
\begin{equation}
    {\rm Cov}(\delta  B)=C
\end{equation}
while retaining the simple Gaussian likelihood penalty
\begin{equation}
      z^T  z.
\end{equation}
The fitted Cholesky coordinates therefore should not themselves be
interpreted as pulls of individual physical branching fractions, which are instead shown in Fig. \ref{fig:BR_shifts}. We observe that the $W$ boson branching fraction to the $\tau$ shows the largest deviation, whereas changes in the $\tau$ branching fractions do not have a large impact.

For the $W$ boson, the correlated inputs \cite{ParticleDataGroup:2026mpi} are
\begin{align}
{\cal B}(W\rightarrow e\nu) &= 0.1071\pm0.0016,\\
{\cal B}(W\rightarrow\mu\nu) &= 0.1063\pm0.0015,\\
{\cal B}(W\rightarrow\tau\nu) &= 0.1138\pm0.0021,
\end{align}
with the correlation matrix \cite{ParticleDataGroup:2026mpi}
\begin{equation}
\rho_W=
\begin{pmatrix}
1 & 0.14 & -0.20\\
0.14 & 1 & -0.12\\
-0.20 & -0.12 & 1
\end{pmatrix}.
\end{equation}
The hadronic $W$ branching fraction is derived by closure,
\begin{equation}
    {\cal B}(W\rightarrow{\rm had})
    =
    1-B_e-B_\mu-B_\tau .
\end{equation}

The three correlated one-prong $\tau$ branching fractions \cite{ParticleDataGroup:2026mpi} are
\begin{align}
{\cal B}(\tau^-\rightarrow\pi^-\nu_\tau)
    &=0.1082\pm0.0005,\\
{\cal B}(\tau^-\rightarrow\pi^-\pi^0\nu_\tau)
    &=0.2549\pm0.0009,\\
{\cal B}(\tau^-\rightarrow\pi^-2\pi^0\nu_\tau)
    &=0.0926\pm0.0010.
\end{align}
Their covariance uses the adopted correlation proxy \cite{ParticleDataGroup:2026mpi}
\begin{equation}
\rho_\tau=
\begin{pmatrix}
1 & 0.02 & -0.17\\
0.02 & 1 & -0.37\\
-0.17 & -0.37 & 1
\end{pmatrix}.
\end{equation}
The separate $3p0n$ and $3pXn$ branching fractions are varied as independent
absolute Gaussian nuisances. The leptonic $\tau$ branching fractions are
held fixed, and the residual hadronic category is adjusted so that the full
$\tau$ branching-fraction partition remains normalized. 

Several response parameters are held fixed in the baseline.
These include the common hadronic reconstruction/acceptance efficiency $\epsilon_{\rm had,reco}=0.95$, the top orientation parameters $\omega_{HH}$, $\omega_{HL/LH}$, and $\omega_{LL}$, the $\tau$ decay-mode migration matrix, the $c,s,u,d$ conditional charge-response parameters, and the leptonic $\tau$ branching fractions. 

The Gaussian covariance construction is used only as an approximation of the
nonlinear profile likelihood for the scan in Fig.~\ref{fig:mu_cuts}. If $D$ denotes the reconstructed-count
derivatives with respect to the 24 unit nuisance coordinates, the
linearized Gaussian covariance is
\begin{equation}
    C_{\rm diag}
    =
    V_{\rm stat}
    +
    DD^T,
    \qquad
    V_{\rm stat}
    =
    {\rm diag}(  N).
\end{equation}

The primary exclusion, discovery, and model-discrimination results instead rebuild the full physical response as the nuisance coordinates move and
profile the exact Poisson likelihood described in Sec. \ref{sec:analysis}.

\section{Statistical Framework}
\label{App:stats}

\subsection{Mass Reach}

For each hypothesis test, the observable vector, detector response, and the Poisson likelihood-ratio statistic are constructed as per \eqref{eq:q_stat}. The detector, tagging, normalization, and branching-fraction nuisance parameters are profiled,
\begin{equation}
 q_{\rm prof}(H_1\mid H_0)
=
\min_{\eta}
q(H_1\mid H_0;\eta).
\end{equation}

The full nonlinear response is rebuilt as the nuisance parameters move, and the covariance-based Gaussian statistic is used only as a diagnostic. For the expected exclusion reach, the nominal SM prediction is used as the Asimov dataset and the corresponding $Z'$ model $i$ at mass $M_i$ is tested, 
\begin{equation}
q^{\rm excl}_i(M_i)
\equiv
q_{\rm prof}
\left(
i,M_i
\mid
{\rm SM}
\right).
\end{equation}
We define the corresponding Asimov separation $Z^{\rm excl}_{A,i}(M_i) = \sqrt{q^{\rm excl}_i(M_i)}$, and adopt the one-sided 95\% Gaussian threshold $Z^{\rm excl}_{A,i}\geq\Phi^{-1}(0.95) = 1.645$, or equivalently $q^{\rm excl}_i \geq 2.706$. This threshold is evaluated on a discrete grid of simulated mass points, and the quoted exclusion reach is the interpolated high-mass crossing of this threshold. For discovery, the $Z'$ model $i$ at mass $M_i$ is used as the Asimov truth and the Standard Model is tested, 
\begin{equation}
q^{\rm disc}_i(M_i)
\equiv
q^{\rm prof}
\left(
{\rm SM}
\mid
i,M_i
\right).
\end{equation}
The corresponding expected discovery significance is $Z^{\rm disc}_{A,i}(M_i)
= \sqrt{q^{\rm disc}_{i}(M_i)}$. Discovery is defined using the conventional one-sided $5\sigma$ requirement, $Z^{\rm disc}_{A,i} \geq 5$, or equivalently, $q^{\rm disc}_{i} \geq 25$. Since $q_{\rm prof} \left( i,M_i \mid {\rm SM} \right) \neq q_{\rm prof} \left( {\rm SM} \mid i,M_i \right)$ in general, we perform independent evaluations of the exclusion and discovery statistics and present them in Fig. \ref{fig:reach_3TeV} and Fig. \ref{fig:reach_10TeV}.

\subsection{Mass Resolution}

For the mass resolution, model $i$ with a test mass $M_j$, is tested against the Asimov truth mass $M_i$ of the same model as in \eqref{eq:q_stat}, and the nuisance parameters are profiled. For an Asimov dataset generated at the model point $(i,M_i)$, the likelihood minimum occurs at the true mass $M_j=M_i$, and $q_{i,{\rm prof}}(M_i\mid M_i) = 0$ up to numerical minimization precision. More generally, we define 

\begin{equation}
    q_{i,\rm prof}(M_j\mid M_i) =     \min_\eta q_i(M_j\mid M_i;\eta),
\end{equation}
and the global minimum of the profiled statistic with respect to the tested mass is then defined as
\begin{equation}
q_{i,\min}(M_i)
=
\min_{M_j}
q_{i,{\rm prof}}(M_j\mid M_i),
\end{equation}
in order to construct the profile-likelihood difference
\begin{equation}
\Delta q_i(M_j\mid M_i)
=
q_{i,{\rm prof}}(M_j\mid M_i)
-
q_{i,\min}(M_i).
\end{equation}
It is this difference $\Delta q$, rather than the absolute value of $q_{\rm prof}$, that determines the confidence interval for the mass parameter. Treating $M_{Z'}$ as one parameter of interest, the expected two-sided 95\% profile-likelihood confidence set is defined by $\mathcal{C}^{95}_i(M_i) = \left\{ M_j: \Delta q_i(M_j\mid M_i) \leq \chi^2_{1,0.95} \right\}$ as seen in Fig. \ref{fig:reach_vs_resolution}, with $\Delta q_{95} = \chi^2_{1,0.95} = 3.841$.
For a single bounded confidence interval, the lower and upper threshold crossings satisfy $\Delta q_i \left( M_{i,\pm}^{95} \mid M_i \right) = 3.841$. The corresponding asymmetric mass uncertainties are $ \delta M_{i,\pm}^{95} = \mp M_i\pm M_{i,\pm}^{95}$. The diagonals of Fig. \ref{fig:discrimination_25} and Fig. \ref{fig:discrimination_discovery_frontier} quote the symmetric half-width
\begin{equation}
\Delta M_i^{95}
=
\frac{
M_{i,+}^{95}
-
M_{i,-}^{95}
}{2},
\end{equation}
and the corresponding fractional mass resolution
\begin{equation}
R_{M,i}^{95}
=
\frac{
\Delta M_i^{95}
}{
M_i
}.
\end{equation}

\subsection{Model Discrimination}

For an Asimov truth model $i$ with mass $M_i$, we construct $n_a = \mu_a^i(M_i,\eta=0)$, with the test hypothesis model $j$ at mass $M_j$ predicting $\mu_a^j(M_j,\eta)$. The corresponding directional statistic is evaluated as in \eqref{eq:q_stat} and after nuisance profiling,
\begin{equation}
q_{j|i,{\rm prof}}(M_j\mid M_i)
=
\min_{\eta}
q_{j|i}(M_j\mid M_i;\eta).
\end{equation}
The ordering of the model labels is fixed throughout: $i$ denotes the Asimov/reference model and $j$ the tested hypothesis. For the conditional fixed-mass discrimination in Fig. \ref{fig:discrimination_25}, both hypotheses are evaluated at the same numerical mass,
\begin{equation}
q_{j|i}^{\rm fixed}(M)
=
q_{j|i,{\rm prof}}(M\mid M),
\end{equation}
and the corresponding directional Asimov separation is $Z_{j|i}^{\rm fixed}(M) = \sqrt{q_{j|i}^{\rm fixed}(M)}$. Because the nuisance parameters are optimized under model $j$ while the Asimov data are generated under model $i$, the statistic is directional and in general
\begin{equation}
q_{j|i}^{\rm fixed}(M)
\neq
q_{i|j}^{\rm fixed}(M).
\end{equation}

Additionally, we also profile the mass of the tested model in Fig. \ref{fig:discrimination_discovery_frontier}, 
\begin{equation}
q_{j|i}^{\rm mass-prof}(M_i)
=
\min_{M_j,\eta}
q_{j|i}(M_j\mid M_i;\eta).
\end{equation}
The resulting directional expected separation is $Z_{j|i}^{\rm mass-prof}(M_i) = \sqrt{q_{j|i}^{\rm mass-prof}(M_i)}$. The reverse comparison is once again a separate directional experiment in which model $j$ is the Asimov truth. If its truth mass is $M_j$, then $q_{i|j}^{\rm mass-prof}(M_j) = \min_{M_i,\eta} q_{i|j}(M_i\mid M_j;\eta)$. Hence, in general,
\begin{equation}
q_{j|i}^{\rm mass-prof}(M_i)
\neq
q_{i|j}^{\rm mass-prof}(M_j),
\end{equation}
and no symmetrization of the pairwise statistic is performed.

The decoupling limit is included explicitly for the tested-model mass. As $M_j\rightarrow\infty$, model $j$ approaches the Standard Model prediction, so that
\begin{equation}
\lim_{M_j\rightarrow\infty}
q_{j|i,{\rm prof}}(M_j\mid M_i)
=
q_{\rm prof}
\left(
{\rm SM}
\mid
i,M_i
\right).
\end{equation}

In both the fixed-mass and profiled-mass cases, we define $Z_{j|i} = \sqrt{q_{j|i}}$ and adopt $Z_{j|i} \geq 1.645$, or equivalently, $q_{j|i} \geq 2.706$ as a working one-sided expected-separation criterion corresponding to the Gaussian 95\% threshold. This criterion is used to summarize the expected Asimov separation between competing BSM hypotheses. Since the sampling distribution of the directional model discrimination statistic has not been separately calibrated with pseudoexperiments for every ordered model pair and truth mass, this threshold is not interpreted as an independently coverage-calibrated 95\% frequentist confidence level \cite{Cowan:2010js}, but only as an expected significance. 

\bibliographystyle{elsarticle-num}
\bibliography{bibliography.bib}

\end{document}